\documentclass[
  reprint,              
  amsmath,              
  amssymb,              
  aps,                  
  prx,                  
  superscriptaddress,   
  floatfix,             
]{revtex4-2}

\usepackage{lipsum}
\usepackage{csquotes}
\usepackage[bookmarks, bookmarksnumbered]{hyperref}
\usepackage{bookmark}
\usepackage[capitalise]{cleveref}

\usepackage[inline]{enumitem}
\usepackage{adfbullets}

\usepackage{xparse}
\usepackage{mathtools}
\usepackage{amsfonts}
\usepackage{amssymb}
\usepackage{amsmath}
\usepackage{amsthm}
\usepackage{bbm}
\usepackage{tensor}

\newtheorem{definition}{Definition}
\newtheorem{theorem}{Theorem}
\newtheorem{proposition}{Proposition}

\ExplSyntaxOn

\cs_new:Npn \l__envelop:nnn #1 #2 #3 { #1 #3 #2 }
\cs_new:Npn \l__envelop:nnnn #1 #2 #3 #4 
  {
    \use:c { \cs_to_str:N #1 l } #2 
    #4
    \use:c { \cs_to_str:N #1 r } #3
  }

\NewDocumentCommand { \envelop } { o m m m }
  {
    \IfNoValueTF { #1 }
      {
        \l__envelop:nnn { #2 } { #3 } { #4 }
      }
      {
        \l__envelop:nnnn { #1 } { #2 } { #3 } { #4 }
      }
  }

\NewDocumentCommand { \parens } { o m } { \envelop [ #1 ] { (  } { )  } { #2 } }
\NewDocumentCommand { \bracks } { o m } { \envelop [ #1 ] { [  } { ]  } { #2 } }
\NewDocumentCommand { \curlys } { o m } { \envelop [ #1 ] { \{ } { \} } { #2 } }

\NewDocumentCommand { \set } { m o }
  {
    \IfNoValueTF { #2 }
      {
        \mathbbm{#1}
      }
      {
        \mathbbm{#1}^{#2}
      }
  }

\NewDocumentCommand { \defset } { o m } { \curlys [ #1 ] { #2 } }

\NewDocumentCommand { \cll } { m } { \mathcal { #1 } }

\NewDocumentCommand { \rn } { o } { \set { R } [ #1 ] }
\NewDocumentCommand { \cn } { o } { \set { C } [ #1 ] }

\NewDocumentCommand { \family } { o m m } 
  {
      \envelop [ #1 ] { ( } { ) \c_math_subscript_token { #3 }  } { #2 }
  }

\NewDocumentCommand { \abs } { o m } { \envelop [ #1 ] { \lvert } { \rvert } { #2 } }

\NewDocumentCommand { \norm } { o m o } 
  {
    \IfNoValueTF { #3 }
      {
        \envelop [ #1 ] { \lVert } { \rVert } { #2 } 
      }
      {
          \envelop [ #1 ] { \lVert } { \rVert \c_math_subscript_token { #3 } } { #2 } 
      }
  }

\NewDocumentCommand { \cartprod } { } { \mathbin { \times } }

\NewDocumentCommand { \id } { o } 
  {
    \IfNoValueTF { #1 } 
      {
        \text { id } 
      }
      { 
        \text { id } \c_math_subscript_token { #1 } 
      } 
  }

\NewDocumentCommand { \card } { o m } { \envelop [ #1 ] { \lvert } { \rvert } { #2 } }

\NewDocumentCommand { \eqclass } { o m } { \bracks [ #1 ] { #2 } }

\NewDocumentCommand { \hilb } { m } { \mathfrak { #1 } }

\NewDocumentCommand { \linspan } { o m } { \text { span } \parens [ #1 ] { #2 } }

\NewDocumentCommand { \linker } { o m } { \text { ker } \parens [ #1 ] { #2 } }

\NewDocumentCommand { \dom } { o m } { \text { Dom } \parens [ #1 ] { #2 } }

\NewDocumentCommand{ \img } { o m } { \text { Img } \parens [ #1 ] { #2 } }

\NewDocumentCommand { \commutator } { o m } { \bracks [ #1 ] { #2 } }

\NewDocumentCommand { \anticommutator } { o m } { \curlys [ #1 ] { #2 } }

\NewDocumentCommand { \bra } { o m } { \envelop [ #1 ] { \langle } { | } { #2 } }
\NewDocumentCommand { \ket } { o m } { \envelop [ #1 ] { | } { \rangle } { #2 } }
\NewDocumentCommand { \braket } { o m m } 
  { 
    \envelop [ #1 ] { \langle } { \rangle } { #2 \,|\, #3 } 
  }

\NewDocumentCommand { \group } { m } { \mathsf { #1 } }

\NewDocumentCommand { \stab } { o m o } 
  {
    \IfNoValueTF { #1 }
      {
        \mathsf{Stab} \parens [ #3 ] { #2 } 
      }
      {
        \mathsf{Stab} \c_math_subscript_token { #1 } \parens [ #3 ] { #2 } 
      }
  }

\NewDocumentCommand { \orb } { o m o } 
  {
    \IfNoValueTF { #1 }
      {
        \mathsf{Orb} \parens [ #3 ] { #2 } 
      }
      {
        \mathsf{Orb} \c_math_subscript_token { #1 } \parens [ #3 ] { #2 } 
      }
  }

\NewDocumentCommand { \pviz } { o m m } { \envelop [ #1 ] { \langle } { \rangle } { #2, #3 } }

\NewDocumentCommand { \frozen } { o m } { \mathrm { froz } \parens [ #1 ] { #2 } }

\NewDocumentCommand { \cop } { m } 
  { 
    c \c_math_superscript_token {\dagger} \c_math_subscript_token { #1 } 
  }

\NewDocumentCommand { \aop } { m } 
  { 
    c \c_math_subscript_token { #1 } 
  }

\NewDocumentCommand { \copi } { m } 
  { 
    \tilde{c} \c_math_superscript_token {\dagger} \c_math_subscript_token { #1 } 
  }

\NewDocumentCommand { \aopi } { m } 
  { 
    \tilde{c} \c_math_subscript_token { #1 } 
  }

\NewDocumentCommand { \mz } { } { \makebox [ \widthof { + } ] { 0 } }

\ExplSyntaxOff

\usepackage{xcolor}
\usepackage{tikz}
\usetikzlibrary{
    matrix,
    positioning, calc,
    arrows.meta,
    patterns, patterns.meta,
    decorations.pathreplacing,
}

\tikzset{
    dot/.style = {
        draw = none, fill = #1, circle,
        outer sep = 0em, inner sep = 0em, minimum width = 0.3em 
    },
    pics/dimer/.style = { 
        code = {
            \node[dot = #1] at (0, 0) {};
            \node[dot = #1] at (0.4, 0) {} edge[very thick, #1] (0, 0); 
        },
    },
    pics/dimer arc/.style args = {#1 and #2}{
        code = {
            \node[dot = #2] at (0.4, 0) {};
            \node[dot = #2] at (0.8, 0) {} edge[very thick, #2] (0.4, 0); 

            \node[dot = #1] at (0, 0) {};
            \node[dot = #1] at (1.2, 0) {} edge[very thick, #1, bend right = 60] (0, 0); 
        },
    },
}

\begin{document}

\title{Hilbert space fragmentation from compatibility of local eigenstates}

\author{Vitor M. Pereira}
\affiliation{Departamento de Física, Universidade Federal de Minas Gerais,}
\author{Rodrigo F. Saliba}
\affiliation{Departamento de Física, Universidade Federal de Minas Gerais,}
\author{Raphael C. Drumond}
\affiliation{Departamento de Matemática, Universidade Federal de Minas Gerais}

\date{\today}

\begin{abstract}
    Hilbert space fragmentation (HF) is a particular kind of violation of the Eigenstate Thermalization Hypothesis (ETH) where the dynamical evolution of the system breaks up in a exponentially large, in system size, number of dynamically disconnected subspaces called fragments. In this paper, we study some commonalities present in some one-dimensional fragmented models and if and how they contribute to the presence of HF in them. Notably, all such models are composed of sums of local terms, at least one of which is largely degenerate. A basis set of these degenerates eigenstates of the local terms may be enough to construct eigenstates for the global Hamiltonian and may produce an exponentially large, in system size, number of such eigenstates, thereby guaranteeing HF. We call such sets of eigenstates exponential and characterize them by means of a compatibility relation among the eigenstates. Finally, we verify that this characterization may be applied to establish the fragmentation of different models and we do so for some already studied models.
\end{abstract}

\maketitle

\tableofcontents

\section{Introduction}

The topic of thermalization or its abscense in isolated quantum systems has attracted attention in recent years \cite{Rigol-Dunjko-Olshanii2008, Santos-Rigol2010, Polkovnikov-Sengupta-Silva-Vengalattore2011, Gring-Kuhnert-Langen-Kitagawa-Rauer-Schreitl-Mazets-Smith-Demler-Schmiedmayer2012, Nandkishore-Huse2015, DAlessio-Kafri-Polkovnikov-Rigol2016, Essler-Fagotti2016, Gogolin-Eisert2016, Kaufman-Tai-Lukin-Rispoli-Schittko-Preiss-Greiner2016, Mori-Ikeda-Kaminishi-Ueda2018, Turner-Michailidis-Abanin-Serbyn-Papic2018, Abanin-Altman-Bloch-Serbyn2019, Moudgalya-Bernevig-Regnault2022, Chandran-Iadecola-Khemani-Moessner2023}. In such systems, thermalization is linked to the Eigenstate Thermalization Hypothesis (ETH), a sort of quantum version of the Ergodic Hypothesis, which restricts the behaviour of the matrix elements of local operators if they are to thermalize \cite{Deutsch1991, Srednicki1994, DAlessio-Kafri-Polkovnikov-Rigol2016, Deutsch2018}. Briefly, the ETH states that the expectation value of these operators on eigenstates of the Hamiltonian which are close in energy do not fluctuate much. In other words, that the expectation value be a smooth function of the energy of the eigenstates. There are two versions of the ETH, the \emph{strong ETH} which requires that \emph{all} energy eigenstates satisfy it and the \emph{weak ETH} which requires only that almost all energy eigenstates satisfy it, that is, a zero measure set of such eigenstates may violate it.

Hilbert space fragmentation (HF), also referred as Hilbert space shattering \cite{Khemani-Hermele-Nandkishore2020} or jamming \cite{Zadnik-Fagotti2021, Balasubramanian-Gopalakrishnan-Sarang-Khudorozhkov-Lake2024}, is a particular kind of violation of the ETH which first gained attention in the context of dipole-conserving models \cite{Pai-Pretko-Nadkishore2019, Sala-Rakovszky-Verresen-Knap-Pollmann2020, Khemani-Hermele-Nandkishore2020} though it seems that HF may have already been encountered previously \cite{Ritort-Sollich2003, Bergholtz-Karlhede2005, Bergholtz-Karlhede2006, Olmos-Müller-Lesanovsky2010, Sikora-Shannon-Pollmann-Penc-Fulde2011, Nakamura-Wang-Bergholtz2012, vanHorssen-Levi-Garrahan2015, Lan-vanHorssen-Powell-Garrahan2018, Gopalakrishnan-Bahti2018}. Further work has since been done verifying fragmented models and investiganting the origins and dynamics of such systems \cite{Moudgalya-Bernevig-Regnault2022, Caha-Nagaj18, Rakovzsky-Sala-Verresen-Knap-Pollman20, Yang-Liu-Gorshkov-Iadecola2020, Hahn-McClarty-Luitz2021, Moudgalya-Prem-Nandkishore-Regnault-Bernevig2021, Zadnik-Fagotti2021, Moudgalya-Motrunich2022, Chattopadhyay-Mukherjee-Sengupta-Sen2023, Aditya-Dhar-Sen2024, Balasubramanian-Gopalakrishnan-Sarang-Khudorozhkov-Lake2024, Stahl-Nandkishore-Hart2024, Stephen-Hart-Nandkishore2024, Aditya2025, Khudorozhkov-Stahl-Hart-Nandkishore2025, Stahl-Hart-Khudorozhkov-Nandkishore2025, Han-Chen-Lake2026}. A fragmented system is one in which the Hilbert space decomposes as a direct sum of an exponential, in the size of the system, number of dynamically disconnected subspaces, called Krylov subspaces, also referred to simply as fragments. These Krylov subspaces may be of any dimension, from one dimensional subspaces, called frozen subspaces, to exponentially, in system size, large dimensions. 

Hilbert space fragmentation violates (strong) ETH in that certain energy eigenstates may belong to particularly small fragments and, therefore, never thermalize as they are dynamically trapped in that subspace. The degree of violation is usually classified according to the presence or absence of a dominating fragment. Let $D_{\mathrm{max}}$ denote the dimension of the largest Krylov subspace and $D$ the dimension of the system's Hilbert space. If, in the thermodynamic limit, we have $D_{\mathrm{max}}/D \to 0$, the system is said to be strongly fragmented and if $D_{\mathrm{max}}/D \to 1$, it is said to be weakly fragmented \cite{Khemani-Hermele-Nandkishore2020}. All fragmented systems at a minimum, violate the strong ETH, but strongly fragmented systems, having no dominating fragment, necessarily also violate weak ETH. Note, however, that weakly fragmented systems may also violate the strong ETH if the dynamics restricted to the dominating fragment violates ETH by other means \cite{Moudgalya-Prem-Nandkishore-Regnault-Bernevig2021, Yang-Liu-Gorshkov-Iadecola2020}.

A natural line of inquiry about HF systems is to investigate the possibility of non-obvious conserved quantities in these models that would give rise to the fragments as symmetry sectors of these quantities. Progress in this area was made in Ref \cite{Rakovzsky-Sala-Verresen-Knap-Pollman20}, showing that the fragments are labelled by highly non-local conserved quantities called statistically localized integrals of motion (SLIOMs). Further work on SLIOMs was made in Ref \cite{Moudgalya-Motrunich2022} by studying the algebra consisting of all the operators that simultaneously commute with all terms of the Hamiltonian, the so called commutant algebra. It was then shown that the SLIOMs are a particular basis for this algebra. This work also provides a particularly clear delineation of the diference between the direct sum decomposition of the Hilbert space arising due to \enquote{regular} symmetries and due to fragmentation in terms of the growth of the dimension of the commutant algebra. The number of symmetry sectors of \enquote{regular} symmetries grows only polynomially. 

In this paper we investigate some common features of many fragmented systems in one dimensional chains and how it may lead to fragmentation. Specifically the considered models all have (i) Hamiltonians composed of translates of local terms, though they are not necessarily translation invariant and (ii) local terms with few transitions or, equivalently, a large kernel. Essentially, the construction (i) of these families of fragmented models allows the existence of a particular class of eigenstates of the model Hamiltonian, those which are also eigenstates of each of the local terms. Combined with (ii) or, more generally, the existence of large eigenspaces for the local terms, we may be able to use these \enquote{local} eigenstates to construct \enquote{global} ones. That is, eigenstates for the chain Hamiltonian on a arbitrary number of sites.

This paper is divided as follows. In \cref{sec:basic-definitions} we establish some basic definitions that will be used along with a formal definition of fragmentation for chain systems. We do not claim the given definition captures all there is about HF but it will be enough for our purposes. In \cref{sec:two-site-interaction-chain} we carry out the investigation plan laid out in the previous paragraph in the context of chain models compose of local terms that act on at most two sites. We present a relation among product states that indicate when we are able to combine, in a prescribed manner, to obtain a state for a larger chain. Depending on the number and properties of these states we may be able to produce an exponentially large, on the chain size, number of such states, thereby establishing fragmentation. Following that, we analysed some known fragmented models and show that their fragmentation can be established using this approach. In \cref{sec:discussion} we discuss how restrictive are the conditions required to establish fragmentation in this way and what factors contribute to their satisfaction. Along with the already mentioned existence of a large eigenspace in the local terms, we show that their invariance under a particular type of permutation of the sites of the chain also helps. This invariance is present in all the models presented in \cref{sec:two-site-interaction-chain}. In \cref{sec:chain-general-interaction} we generalized the previous discussion, removing the restriction that the local terms act on, at most, two sites. We also analyse two more known fragmented models showing that the approach still holds and further discuss the requirements put on the models. We conclude in \cref{sec:summary-outlook} with a summary and some questions left open.

\section{Basic definitions}
\label{sec:basic-definitions}


We start by presenting a more formal definition of Hilbert space fragmentation and the elements involved in it and delimiting the kinds of systems with which we shall work. First, the definition of Krylov subspaces and associated concepts:

\begin{definition}
    \label{def:krilov-subspace}
    Let $\hilb{H}$ be a Hilbert space, $H: \hilb{H} \to \hilb{H}$ a self-adjoint operator on it and $\ket{\psi} \in \hilb{H}$ some state. The \emph{Krylov subspace} associated to $\ket{\psi}$ under $H$, noted $\hilb{K}\parens{H, \ket{\psi}}$, is the subspace
    \begin{equation*}
        \hilb{K}\parens{H, \ket{\psi}}
        \coloneqq \linspan{\defset{
            e^{-iHt/\hbar}\ket{\psi} \mid t \in [0, \infty)
        }}
    \end{equation*}
\end{definition}

\begin{definition}
    \label{def:fragmented-set}
    Let $\hilb{H}$ be a Hilbert space, $H: \hilb{H} \to \hilb{H}$ a self-adjoint operator on it and $\cll{K} \subseteq \hilb{H}$ a collection of states. We define the set of fragments induced by $\cll{K}$ under $H$, denoted $\mathrm{frag}\parens{H, \cll{K}}$ as the Krylov subspaces associated with the states in $\cll{K}$:
        \[
            \mathrm{frag}\parens{H, \cll{K}}
            \coloneqq \defset{\hilb{K}\parens{H, \ket{\psi}} \mid \ket{\psi} \in \cll{K}}.
        \]
\end{definition}

The operator $H$ in both definitions will always be taken to be the Hamiltonian of the system such that the exponential represents the time evolution operator. Whenever the Hamiltonian is understood, we shall omit it and write simply $\hilb{K}\parens{\ket{\psi}}$ for the Krylov subspace associated with a given state $\ket{\psi}$ and, similarly, $\mathrm{frag}\parens{K}$ for the set o Krylov subspaces generated by a given set o states. 

\begin{definition}
    \label{def:covering-set-states}
    Let $\hilb{H}$ be a Hilbert space, $H: \hilb{H} \to \hilb{H}$ a self-adjoint operator on it, $\cll{K} \subseteq \hilb{H}$ a collection of states and $\mathrm{frag}\parens{\cll{K}}$ the set of fragments generated by $\cll{K}$ under $H$. The set $\cll{K}$ is said to be a covering set of states if, and only if:
        \[
            \hilb{H}
            = \bigoplus_{\hilb{K} \in \mathrm{frag}\parens{\cll{K}}} \hilb{K}.
        \]
\end{definition}

In terms of the previous definition, Hilbert space fragmentation asserts the existence of at least one set of covering states such that the number of fragments generated by it has an exponential growth on system size. To properly define this last part, we note that it is, strictly speaking, necessary to consider families of systems with an adequate notion of size. We shall do so for a particular kind of system defined on chains.

A finite chain is any finite set, $\Lambda$. Its elements are called site and the number of sites is its cardinality, $\card{\Lambda}$. For simplicity, for any $L \in \set{N}$, we shall refer to any $L$-site chain simply by $L$, viewed, when needed as the ordinal $\defset{0, \dotsc, L - 1}$. Now:

\begin{definition}
    \label{def:chain-Hilbert-space}
    Let $L \in \set{N}$ and $\hilb{h}$ be a $d$-dimensional Hilbert space. The tensor power
    \[
        \hilb{h}^{\otimes L}
        \coloneqq \bigotimes_{i = 0}^{L - 1} \hilb{h}
    \]
    will be called the $L$-site chain Hilbert space based on $\hilb{h}$.
\end{definition}

\begin{definition}
    \label{def:local-term}
    Let $L \in \set{N}$, $\hilb{h}$ be a $d$-dimensional Hilbert space and $\hilb{H}$ be the associated $L$-site chain Hilbert space. Given $l \in \set{N}$, a self-adjoint operator, $h: \hilb{H} \to \hilb{H}$ is called $l$-local if and only if 
    \[
        h
        = \underbrace{
            \id \otimes \dotsb \otimes \id}_{i \text{ times}
        } \,\otimes\, \tilde{h} \otimes \underbrace{
            \id \otimes \dotsb \otimes \id}_{L - l - i \text{ times}
        }
    \]
    for some $0 \le i \le L - l$ and self-adjoint operator $\tilde{h}$ on $\hilb{h}^{\otimes l}$. 
\end{definition}

In general, we shall write $l$-local operators obtained from $h: \hilb{h}^{\otimes l} \to \hilb{h}^{\otimes l}$ as $h_{i}$, which indicates that it acts on the sites $\defset{i, \dotsc, i + l - 1}$. In particular, it is immediate that a given operator $h$ gives rise to many $l$-local terms on a given $L$-site chain.

The particular type of Hamiltonian on chains in which we are interested are the ones that are construct from sums of local terms acting on the sites of the chain:
\begin{definition}
    \label{def:chain-hamiltonian}
    Let $L \in \set{N}$, $\hilb{h}$ be a $d$-dimensional Hilbert space and $\hilb{H}$ be the associated $L$-site chain Hilbert space. A self-adjoint operator, $H^{\parens{L}}: \hilb{H} \to \hilb{H}$ will be called a chain Hamiltonian on $\hilb{H}$ if, and only if:
    \begin{enumerate}

        \item It is of the form
            \[
                H^{\parens{L}}
                \coloneqq \sum_{i = 0}^{L - l} \lambda_{i}h_{i}
            \]
            for $l$-local terms $h_{i}$ and complex numbers $\lambda_{i}$. In this case it is said to be constructed from $h$.

        \item It is a sum of chain Hamiltonians constructed from a finite set of terms $h,h', h'', \dotsc$, each acting on possibly different number of sites. 
    \end{enumerate}
\end{definition}


For these kind of systems, we have (i) a well defined notion of size, the number of sites of the chain and (ii) a corresponding way of increasing the system size. That is, if we have a $L$-site chain with Hamiltonian $H^{\parens{L}}$, as above:
\begin{equation}
    H^{\parens{L}}
    = \sum_{i = 0}^{L - l} \lambda_{i} h_{i}
\end{equation}
for some $l$-local term $h$, then the corresponding Hamiltonian for a $\parens{L + 1}$-site chain is simply
\begin{equation}
    H^{\parens{L + 1}}
    = H^{\parens{L}} + \lambda_{L - l + 1} h_{L - l + 1}
    = \sum_{i = 0}^{L - l + 1} \lambda_{i} h_{i}.
\end{equation}

Finally, for these kind of systems defined on chains, we may define fragmentation as:
\begin{definition}
    \label{def:fragmentation-chain-systems}
    Let $\hilb{h}$ be a $d$-dimensional Hilbert space and, for each $L \in \set{N}$, let $H^{\parens{L}}$ be a chain Hamiltonian constructed from a finite set $\defset{h, h', h'', \dotsc}$ of local terms and $\cll{K}^{\parens{L}} \subset \hilb{h}^{\otimes L}$, a family of states. The family of systems given by $H^{\parens{L}}$ is said to be fragmented by $\cll{K}^{\parens{L}}$ if, and only if:
    \begin{enumerate}

        \item For each $L$, $\cll{K}^{\parens{L}}$ is a covering set of states under $H^{\parens{L}}$.

        \item The map $L \mapsto |{\mathrm{frag}\parens{H^{\parens{L}}, \cll{K}^{\parens{L}}}}|$ grows as $a^{L}$ for some $a \in \rn$, $a > 1$.
        
    \end{enumerate}
\end{definition}

Note that this definition does not require any sort of \enquote{coherence} between the covering sets of states for different chain sizes. Nonetheless it captures enough of the intuition of fragmented systems for our purposes. In the remainder of this paper we shall prove that given some conditions on the local terms from which the chain Hamiltonian is built, we may always construct, for each $L$, a covering set of states with the required growth. That is, that such systems are fragmented. 

Finally, observe that, for every $L$-site chain, the set of eigenstates of a given chain Hamiltonian is a covering set of states. The number of fragments generated by the family of all such sets grows as $d^{L}$. Hence, every chain system is, under the given definition, fragmented by its set of eigenstates. The interest in fragmentation, however, is usually focused on sets of product states which typically excludes the entire set of eigenstates. More recently, there has been interest in sets containing entangled states, which Ref \cite{Moudgalya-Motrunich2022} calls \enquote{quantum fragmentation}.

\section{Chain Hamiltonians with nearest-neighbors interactions}
\label{sec:two-site-interaction-chain}

In this section we prove the main results of the paper, which is that, for a chain systems constructed from multiple local terms, each acting on at most two sites, we can guarantee fragmentation if the local terms satisfy some conditions. These conditions pertain to the structure of the local terms and to the existence of a suitable number of product eigenstates. 

We start by defining and proving some results about the notion of compatibility between product states in a two-site chain. Compatibility is the main notion which enters into the mentioned \enquote{suitable} product eigenstates. We then establish some results about chain systems which are constructed from a single two-site term. Finally, we treat the case of chain systems which are made from various one and two-site local terms. Most of the examples of HF fall in the latter case.

\subsection{Compatibility between states}

In what follows, whenever we mention a product state in a $L$-site chain based on a Hilbert space $\hilb{h}$, $\ket{\psi} \in \hilb{h}^{\otimes L}$, we will refer to its factor on a given site, $i$, as $\ket{\psi_{i}} \in \hilb{h}$. 

\begin{definition}
    \label{def:compatibility}
    Let $\hilb{h}$ be a $d$-dimensional Hilbert space and, for $L, L' \in \set{N}$, $L, L' \ge 2$, $\ket{\psi} \in \hilb{h}^{\otimes L}$ and $\ket{\phi} \in \hilb{h}^{\otimes L'}$ be two product states on the $L$ and $L'$-site chains obtained from $\hilb{h}$. We say that $\ket{\psi}$ is compatible with $\ket{\phi}$, written $\ket{\psi} \prec \ket{\phi}$, if, and only if, $\ket{\psi_{L - 1}} = \ket{\phi_{0}}$. 
\end{definition}

The above definition of compatibility for product states is a particular case of the existence of joint extensions of two given states \cite{Werner1990}. That is, when two states $\ket{\psi} = \ket{\psi_{0}\dotsc\psi_{L - 1}}$ and $\ket{\phi} = \ket{\phi_{0}\dotsc\phi_{L' - 1}}$ are compatible, we can combine them into a state $\ket{\chi} \coloneqq \ket{\psi_{0}\dotsc\psi_{L - 2}\parens{\psi_{L - 1} = \phi_{0}}\phi_{1}\dotsc\phi_{L' - 1}}$ in $\hilb{h}^{\otimes \parens{L + L' - 1}}$. Observe that compatibility, when viewed as a relation between states, is neither reflexive nor symmetric. The above construction gives us a partial operation between product chain states:
\begin{definition}
    Let $\hilb{h}$ be a $d$-dimensional Hilbert space. For any $L, L' \in \set{N}$, $L, L' \ge 2$, we define the partial operation $\ast: \hilb{h}^{\otimes L} \cartprod \hilb{h}^{\otimes L'} \to \hilb{h}^{\otimes \parens{L + L' - 1}}$ by
    \[
        \ket{\psi} \ast \ket{\phi}
        = \ket{
            \psi_{0} \dotsc \psi_{L - 2} 
            \parens{\psi_{L - 1} = \phi_{0}}
            \phi_{1} \dotsc \phi_{L' - 1}
        }
    \]
    if $\ket{\psi} \prec \ket{\phi}$. We shall call it the extension of $\ket{\psi}$ by $\ket{\phi}$. 
\end{definition}

We turn now to the main point of this section. If we are given a set two-site product states, how many states on $L$ sites can be constructed from it by iteratively extending states? 

\begin{definition}
    Let $\hilb{h}$ be a $d$-dimensional Hilbert space and $\cll{S} \subset \hilb{h}^{\otimes 2}$ a finite set of two-site product states. For each $L \in \set{N}$, $L \ge 2$, we define recursively the sets $\cll{S}^{\ast L}$ given by: $\cll{S}^{\ast 2} \coloneqq \cll{S}$ and, for $L > 2$:
    \[
        \cll{S}^{\ast \parens{L + 1}}
        \coloneqq \cll{S}^{\ast L} \ast \cll{S}
        = \defset{
            \ket{\psi} \ast \ket{\phi} 
            \mid
            \ket{\psi} \in \cll{S}^{\ast L}, \ket{\phi} \in \cll{S}
        }.
    \]
\end{definition}
Now, note that because extension is possible only when the two states are compatible, it may very well be that all the sets $\cll{S}^{\ast L}$ are empty for $L > 2$. It may also be the case that we reach some size $L$, past which it is no longer possible to further extend the states already obtained. To investigate this, we follow an approach presented in Ref \cite{Khemani-Hermele-Nandkishore2020} and obtain a recursion relation for the number of $L$-site states that can be formed.

\begin{definition}
    \label{def:compatibility-matrix}
    Let $\hilb{h}$ be a $d$-dimensional Hilbert space, $n \in \set{N}$ and $\cll{S} \coloneqq \defset{\ket{\psi^{\parens{i}}} \in \hilb{h}^{\otimes 2} \mid 0 \le i \le n - 1}$ be a collection of two-site product states. The $n \times n$ matrix $C$ given by
    \[
        C_{ij}
        = \begin{cases}
            1 &\text{if $\ket{\psi^{\parens{j}}} \prec \ket{\psi^{\parens{i}}}$;}
            \\
            0 &\text{otherwise}
        \end{cases}
    \]
    is called the compatibility matrix associated with $\cll{S}$.
\end{definition}

\begin{proposition}
    \label{prop:number-extended-states}
    Let $\hilb{h}$ be a $d$-dimensional Hilbert space, $\cll{S} \coloneqq \defset{\ket{\psi^{\parens{i}}} \in \hilb{h}^{\otimes 2} \mid 0 \le i \le n - 1}$, a collection of two-site product states and $C$ its associated compatibility matrix. For each $L \in \set{N}$, $L \ge 2$ and $0 \le i \le n - 1$, let $N^{\parens{L}}_{i}$ be the number of states in $\cll{S}^{\ast L}$ of the form $\ket{\psi}^{\parens{i}}$ or $\ket{\psi} \ast \ket{\psi^{\parens{i}}}$ for some $\ket{\psi} \in \cll{S}^{\ast \parens{L - 1}}$. It follows that
    \[
        N^{\parens{L + 1}}_{i} 
        = \sum_{j = 0}^{n - 1} C_{ij} N^{\parens{L}}_{j}.
    \]
\end{proposition}
\begin{proof}
    Given $L \in \set{N}$, $L \ge 2$, observe that all states in $\cll{S}^{\ast \parens{L + 1}}$ are of the form $\ket{\phi} \ast \ket{\psi^{\parens{i}}}$ for some $\ket{\phi} \in \cll{S}^{\ast L}$ and $0 \le i \le n - 1$. Fixing $i$, the number $N^{\parens{L + 1}}_{i}$ of states of this form equals the number of states $\ket{\phi}$ compatible with $\ket{\psi^{\parens{i}}}$. Now, either $\ket{\phi} = \ket{\psi^{\parens{j}}}$ for some $0 \le j \le n - 1$ if $L = 2$ or $\ket{\phi} = \ket{\chi} \ast \ket{\psi^{\parens{j}}}$ for some $\ket{\chi} \in \cll{S}^{\ast \parens{L - 1}}$ if $L > 2$. In either case, the number of such states is $N^{\parens{L}}_{j}$ and each such state is compatible with $\ket{\psi^{\parens{i}}}$ if $C_{ij} = 1$. It follows that each of the $N^{\parens{L}}_{j}$ states give rise to $C_{ij}N^{\parens{L}}_{j}$ states of the form $\ket{\phi} \ast \ket{\psi^{\parens{i}}}$. The total number, then, is
    \[
        N^{\parens{L + 1}}_{i}
        = \sum_{j = 0}^{n - 1} C_{ij} N^{\parens{L}}_{j}.
    \]
\end{proof}

\begin{theorem}
    \label{theorem:number-extended-states}
    Let $\hilb{h}$ be a $d$-dimensional Hilbert space, $\cll{S} \coloneqq \defset{\ket{\psi^{\parens{i}}} \in \hilb{h}^{\otimes 2} \mid 0 \le i \le n - 1}$, a collection of two-site product states and $C$ its associated compatibility matrix. For each $L \in \set{N}$, $L \ge 2$ and $0 \le i \le n - 1$, let $N^{\parens{L}}_{i}$ be the number of states in $\cll{S}^{\ast L}$ of the form $\ket{\psi^{\parens{i}}}$ or $\ket{\psi} \ast \ket{\psi^{\parens{i}}}$ for some $\ket{\psi} \in \cll{S}^{\ast \parens{L - 1}}$. It follows that
    \[
        N^{\parens{L}}_{i}
        = \sum_{j = 0}^{n - 1} \parens{C^{L - 2}}_{ij}
    \]
\end{theorem}

This result follows immediately from the previous proposition. From this theorem, we obtain two important results. First, it allows us to determine if a given set of two-site product states allows us to construct, from  them, product states of arbitrary size. 

\begin{proposition}
    \label{prop:extension-nilpotency}
    Let $\hilb{h}$ be a $d$-dimensional Hilbert space, $\cll{S} \coloneqq \defset{\ket{\psi^{\parens{i}}} \in \hilb{h}^{\otimes 2} \mid 0 \le i \le n - 1}$, a collection of two-site product states and $C$ its associated compatibility matrix. The sets $\cll{S}^{\ast L}$ are non-empty for all $L \ge 2$ if, and only if, $C$ is not nilpotent.
\end{proposition}
\begin{proof}
    If $C$ is nilpotent, then $C^{m} = 0$ for some $1 \le m \le n$ and, by \cref{theorem:number-extended-states}, it follows that $N^{\parens{L}}_{i} = 0$ for all $0 \le i \le n - 1$ and $L \ge m + 2$. On the other hand, note that if $\cll{S}^{\ast L} = \varnothing$ for some $L \in \set{N}$, $L \ge 2$, then $\cll{S}^{\ast L'} = \varnothing$ for all $L' \ge L$, by \cref{prop:number-extended-states}. Let $L$ be the smallest value such that $\cll{S}^{\ast L} = \varnothing$. From \cref{theorem:number-extended-states}, it follows that $N^{\parens{L}}_{i}$ is simply the sum of the entries in the $i$th of $C^{L - 2}$. Since all entries in $C$ are non negative, so are those of its powers. It follows that, if $N^{\parens{L}}_{i} = 0$ for some $0 \le i \le n - 1$, then all entries in the $i$th row of $C^{L - 2}$ must be zero. Hence, if all such $N^{\parens{L}}_{i}$ are zero, $C^{L - 2}$ must be the zero matrix.
\end{proof}

Secondly, we can stablish a lower bound for the number of states in $\cll{S}^{\ast L}$ for all chain sizes:
\begin{theorem}
    \label{theorem:number-states-lower-bound}
    Let $\hilb{h}$ be a $d$-dimensional Hilbert space, $\cll{S} \coloneqq \defset{\ket{\psi^{\parens{i}}} \in \hilb{h}^{\otimes 2} \mid 0 \le i \le n - 1}$, a collection of two-site product states and $C$ its associated compatibility matrix. If $\lambda_{\max}$ is the greatest, by absolute value, eigenvalue of $C$, then, for all $L \in \set{N}$, $L > 2$:
    \[
        \card{\cll{S}^{\ast L}}
        \ge \abs{\lambda_{\max}}^{L - 2}.
    \]
\end{theorem}
\begin{proof}
    For a given $L \in \set{N}$, $L > 2$, note, first, that the cardinality of $S^{\ast L}$ is given by the sum, over $0 \le i \le n - 1$, of the number, $N^{\parens{L}}_{i}$, of states of the form $\ket{\phi} \ast \ket{\psi^{\parens{i}}}$ for some $\ket{\phi} \in \cll{S}^{\ast \parens{L - 1}}$, if $L > 2$ or $\ket{\psi^{\parens{i}}}$, for $L = 2$, since, by definition, these are the only elements in $\cll{S}^{\ast L}$. Now, from \cref{theorem:number-extended-states} it follows that
    \[
        \card{\cll{S}^{\ast L}}
        = \sum_{i = 0}^{n - 1} N^{\parens{L}}_{i}
        = \sum_{i,j = 0}^{n - 1} \parens{C^{L - 2}}_{ij}.
    \]
    Now, since $C$ is a non negative matrix, so are its powers. Hence, for all $0 \le i, j \le n - 1$, $\parens{C^{L - 2}}_{ij} = \abs{\parens{C^{L - 2}}_{ij}}$ and we have that
    \[
        \card{\cll{S}^{\ast{L}}}
        = \norm{C^{L - 2}}[1]
    \]
    where $\norm{\cdot}[1]$ is the $l_{1}$-norm on matrices. The result, then, follows from the fact that the $l_{1}$-norm of a matrix is bounded below by its greatest, in absolute value, eigenvalue \cite{Horn-Johnson2013}. 
\end{proof}

Evidently, the above bound is useful only when the greatest eigenvalue of the compatibility matrix associated with a given set of product states is greater then one. This is precisely the case of interest in this paper. In particular, we note also that if this is the case, then the compatibility matrix is necessarily not nilpotent. Thus, we define:

\begin{definition}
    \label{def:exponential-set-states}
    Let $\hilb{h}$ be a $d$-dimensional Hilbert space, $\cll{S} \coloneqq \defset{\ket{\psi^{\parens{i}}} \in \hilb{h}^{\otimes 2} \mid 0 \le i \le n - 1}$, a collection of two-site product states, $C$ its associated compatibility matrix and $\lambda_{\max}$, the greatest, by absolute value, eigenvalue of $C$. We say that $\cll{S}$ is a exponential set of states if, and only if, $\abs{\lambda_{\max}} > 1$. 
\end{definition}

\subsection{Fragmentation} 
\label{subsec:two-site:fragmentation}

We now deal with fragmentation in chain Hamiltonians constructed from local terms acting on two adjacent sites. We start with simple chain Hamiltonians, those constructed from a single local term and then extend the result to ones constructed from two or more such terms. Our main argument is as follows: to exhibit fragmentation it is sufficient to exhibit an exponential, in system size, number of frozen states. Such states are particularly simple in that they all are, necessarily, eigenstates of the chain Hamiltonian. In most fragmented models currently under study, these eigenstates are further characterized by the fact that they are product states and that they are simultaneously eigenstates of all the local terms which make up the chain Hamiltonian. That is, if the chain Hamiltonian on $L$ sites is given by
\begin{equation}
    H^{\parens{L}}
    = \sum_{i = 0}^{L - 2} \lambda_{i}h_{i}
\end{equation}
for some $2$-local term $h$, then the frozen states under $H^{\parens{L}}$ are all eigenstates of $h_{i}$ for each $0 \le i \le L - 2$. 

The existence of such eigenstates can be guaranteed by conditions set only over the local term $h$. If $h$ has a set of mutually orthogonal product eigenstates which is exponential, then, for each chain size, we can form a set of frozen states under the chain Hamiltonian, such that the number of such frozen states grows exponentially with the chain size. To ensure this, we note two results.

\begin{proposition}
    \label{prop:extend-states-eigenstates}
    Let $\hilb{h}$ be a $d$-dimensional Hilbert space, $h: \hilb{h}^{\otimes 2} \to \hilb{h}^{\otimes 2}$ a self-adjoint operator and, for each $L \in \set{N}$, $L \ge 2$, let $H^{\parens{L}}$ be the $L$-site chain Hamiltonian constructed from $h$. If $\cll{S} \subset \hilb{h}^{\otimes 2}$ is a set of product eigenstates of $h$, then all states in $\cll{S}^{\ast L}$ are eigenstates of $H^{\parens{L}}$.
\end{proposition}
\begin{proof}
We proceed by induction on $L$. For $L = 2$, $H^{\parens{2}} = \lambda_{0}h$ and the result is immediate. Now, suppose it holds for some $L \in \set{N}$, $L > 2$. If $\cll{S}^{\ast \parens{L + 1}}$ is empty, then the result is vacuously true. Otherwise, by definition, all its elements are of the form $\ket{\chi} \coloneqq \ket{\psi} \ast \ket{\phi}$ for some $\ket{\psi} \in \cll{S}^{\ast L}$ and $\ket{\phi} \in \cll{S}$. More explicitly, we have
    \[
        \ket{\chi}
        = \ket{\psi_{0}\dotsc\parens{\psi_{L - 1} = \phi_{0}}\phi_{1}}.
    \]
    Additionally, we have that $H^{\parens{L + 1}} = H^{\parens{L}} + \lambda_{L - 1}h_{L - 1}$ such that 
    \[
        H^{\parens{L + 1}}\ket{\chi}
        = \parens{H^{\parens{L}}\ket{\psi}} \ket{\phi_{1}}
            + \ket{\psi_{0}\dotsc\psi_{L - 2}} \parens{\lambda_{L - 1}h\ket{\phi}}
    \]
    with $\ket{\psi}$ being an eigenstate of $H$ and $\ket{\phi}$, an eigenstate of $h$. Hence, $\ket{\chi}$ is an eigenstate of $H^{\parens{L + 1}}$. 
\end{proof}

\begin{proposition}
    \label{prop:orthogonality-extended-states}
    Let $\hilb{h}$ be a $d$-dimensional Hilbert space and $\cll{S} \subset \hilb{h}^{\otimes 2}$ is a set of mutually orthogonal two-site product states, then, for all $L \in \set{N}$, $N \ge 2$, all states in $\cll{S}^{\ast L}$ are also mutually orthogonal.
\end{proposition}
\begin{proof}
    It is immediately true for $L = 2$. Let us suppose it also holds for some $L > 2$. Given two distinct states $\ket{\psi}, \ket{\psi'} \in \cll{S}^{\ast \parens{L + 1}}$, by definition, they may be written as $\ket{\psi} = \ket{\phi} \ast \ket{\chi}$ and $\ket{\psi'} = \ket{\phi'} \ast \ket{\chi'}$ for $\ket{\phi}, \ket{\phi'} \in \cll{S}^{\ast L}$ and $\ket{\chi}, \ket{\chi'} \in \cll{S}$. If $\ket{\phi} \neq \ket{\phi'}$ then, by the induction hypothesis, they are orthogonal and so are $\ket{\psi}$ and $\ket{\psi'}$ as $\braket{\psi}{\psi'} = \braket{\phi}{\phi'}\braket{\chi_{1}}{\chi'_{1}}$. On the other hand, if $\ket{\phi} = \ket{\phi'}$, we must have $\ket{\chi} \neq \ket{\chi'}$ as $\ket{\psi} \neq \ket{\psi'}$. Since the states in $\cll{S}$ are mutually orthogonal, again, so are $\ket{\psi}$ and $\ket{\psi'}$ as $\braket{\psi}{\psi'} = \braket{\phi_{0}\cdots\phi_{L - 2}}{\phi'_{0}\cdots\phi'_{L - 2}}\braket{\chi}{\chi'}$.
\end{proof}

\begin{theorem}
    \label{theorem:simple-chain-fragmentation}
    Let $\hilb{h}$ be a $d$-dimensional Hilbert space, $h: \hilb{h}^{\otimes 2} \to \hilb{h}^{\otimes 2}$ a self-adjoint operator and, for each $L \in \set{N}$, $L \ge 2$, let $H^{\parens{L}}$ be the $L$-site chain Hamiltonian constructed from $h$. If $\cll{S} \subset \hilb{h}^{\otimes 2}$ is an exponential set of mutually orthogonal product eigenstates of $h$ then the family of systems $H^{\parens{L}}$ is fragmented.
\end{theorem}
\begin{proof}
    Let us fix some $L \in \set{N}$, $L \ge 2$. First, note that the number of Krylov subspaces generated by $\cll{S}^{\ast L}$ under $H^{\parens{L}}$ equals the number of states in $\cll{S}^{\ast L}$. This follows because, by \cref{prop:extend-states-eigenstates,prop:orthogonality-extended-states}, the states in $\cll{S}^{\ast L}$ are mutually orthogonal eigenstates of $H^{\parens{L}}$. More specifically, because each state is an eigenstate of $H^{\parens{L}}$, the Krylov subspace generated by $\ket{\psi} \in \cll{S}^{\ast L}$ is simply the line through the origin generated by $\ket{\psi}$ and since the states in $\cll{S}^{\ast L}$ are orthogonal, they generate distinct lines. Note that this also means that these fragments form a direct sum decomposition of the subspace generated by $\cll{S}^{\ast L}$. 

    To obtain a covering set of states, we can simply extend the set $\cll{S}^{\ast L}$ into a basis for $\hilb{h}^{\otimes L}$. Denote this basis as $\cll{K}^{\parens{L}}$. Because it is a basis, it generates $\hilb{h}^{\otimes L}$ and, as a consequence, so do the Krylov subspaces generated by it. In general, however, some of the added basis states will generate the same Krylov subspace. Nonetheless, we have that 
    \[
        \card{\mathrm{frag}\parens{\cll{K}^{\parens{L}}}}
        \ge \card{\mathrm{frag}\parens{\cll{S}^{\ast{L}}}}
        = \card{\cll{S}^{\ast L}}
        \ge \abs{\lambda_{\max}}^{L - 2}
    \]
    by \cref{theorem:number-states-lower-bound}, where $\lambda_{\max}$ is the greatest, by absolute value, eigenvalue of the compatibility matrix associated with $\cll{S}$. Finally, because $\cll{S}$ was taken to be an exponential set of states, we have $\abs{\lambda_{\max}} > 1$. 
\end{proof}

The case for general chain Hamiltonians, those constructed from two or more local terms, is not, in general, simply reducible to the case of simple chain Hamiltonians. The new complexity found in theses cases is the following: let $\hilb{h}^{\otimes 2}$ be an $d$-dimensional Hilbert space and $h, k: \hilb{h}^{\otimes 2} \to \hilb{h}^{\otimes 2}$ self-adjoint operators. Each of theses terms produces, for $L \ge 2$, chain Hamiltonians $H^{\parens{L}}$ and $K^{\parens{L}}$ given by
\begin{equation}
    H^{\parens{L}}
    = \sum_{i = 0}^{L - 2} \lambda_{i}h_{i}
    \quad\text{and}\quad
    K^{\parens{L}}
    = \sum_{i = 0}^{L - 2} \mu_{i}k_{i}
\end{equation}
for some set of parameters $\lambda_{i}, \mu_{i} \in \set{C}$. The \enquote{complete} chain Hamiltonian, the sum $H^{\parens{L}} + K^{\parens{L}}$, in general, cannot be put in analogous form since the parameters $\lambda_{i}$ and $\mu_{i}$ are allowed to depend on the sites of the chain. Despite this, we can still guarantee fragmentation if $h$ and $k$ share enough common eigenstates.
\begin{theorem}
    \label{theorem:general-chain-fragmentation}
    Let $\hilb{h}$ be a $d$-dimensional Hilbert space, $h, k: \hilb{h}^{\otimes 2} \to \hilb{h}^{\otimes 2}$ be self-adjoint operators and, for each $L \in \set{N}$, $L \ge 2$, let $H^{\parens{L}}$ and $K^{\parens{L}}$ be the $L$-site chain Hamiltonian constructed, respectively, from $h$ and $k$. If $\cll{S} \subset \hilb{h}^{\otimes 2}$ is an exponential set of mutually orthogonal product eigenstates of both $h$ and $k$ then the family of systems $H^{\parens{L}} + K^{\parens{L}}$ is fragmented.
\end{theorem}
\begin{proof}
    First, observe that since the states in $\cll{S}$ are simultaneously eigenstates of $h$ and $k$, for a given $L \in \set{N}$, $L \ge 2$, the states in $\cll{S}^{\ast L}$ are eigenstates of $H^{\parens{L}}$ and $K^{\parens{L}}$ by \cref{prop:extend-states-eigenstates}. It follows, that they are also eigenstates of $H^{\parens{L}} + K^{\parens{L}}$. Now, in a manner completely analogous to the proof of \cref{theorem:simple-chain-fragmentation} it follows that $H^{\parens{L}} + K^{\parens{L}}$ is fragmented.
\end{proof}

This theorem readily extends to the case in which the chain Hamiltonian is constructed from a finite set of $2$-local terms.

We point out that the arguments presented so far capture a sort o minimal fragmentation for chain Hamiltonians. For example, in the case of a chain Hamiltonian constructed from two local terms, $h$ and $k$, it is possible for $h + k$ to have product eigenstates which are not eigenstates of $h$ and $k$ separately. If this is the case, the chain Hamiltonian given by
\begin{equation}
    H^{\parens{L}}
    \coloneqq \sum_{i = 0}^{L - 2} \lambda_{i}\parens{h_{i} + k_{i}}
\end{equation}
which is a special case of a chain Hamiltonian constructed from $h$ and $k$, can be treated as a simple chain Hamiltonian and will have more frozen states than in the general case. These extra frozen states may or may not be enough to change the degree of fragmentation, that is, to pass from weak to strong fragmentation. This can also happen with simple chain Hamiltonians. Some particular choice of parameters may increase the number of frozen states. Indeed, this is precisely the case of the pair-flip and Temperley-Lieb models treated in the next subsection.

Finally, we extend the previous theorem by including also chain Hamiltonians constructed from terms acting on a single site, in anticipation of the analysis of some fragmented models. The argument is analogous to that in \cref{theorem:general-chain-fragmentation}:
\begin{theorem}
    \label{theorem:general-and-single-chain-fragmentation}
    Let $\hilb{h}$ be a $d$-dimensional Hilbert space, $h: \hilb{h}^{\otimes 2} \to \hilb{h}^{\otimes 2}$, $k: \hilb{h} \to \hilb{h}$ be self-adjoint operators and, for each $L \in \set{N}$, $L \ge 2$, let $H^{\parens{L}}$ and $K^{\parens{L}}$ be the $L$-site chain Hamiltonian constructed, respectively, from $h$ and $k$. If $\cll{S} \subset \hilb{h}^{\otimes 2}$ is an exponential set of mutually orthogonal product eigenstates of both $h$ and $k_{0}$ and $k_{1}$ then the family of systems $H^{\parens{L}} + K^{\parens{L}}$ is fragmented.
\end{theorem}
\begin{proof}
    %
    We start by showing that, under the given conditions, the states in $\cll{S}^{\ast L}$ are all also eigenstates of $K^{\parens{L}}$. This is the case for $L = 2$ because it was assumed that all states in $\cll{S}$ are simultaneous eigenstates of $h$, $k_{0}$ and $k_{1}$. Suppose it also holds for some $L > 2$ and consider $\ket{\chi} \in \cll{S}^{\ast \parens{L + 1}}$. By definition, $\ket{\chi} = \ket{\psi} \ast \ket{\phi}$ for $\ket{\psi} \in \cll{S}^{\ast L}$ and $\ket{\phi} \in \cll{S}$. If follows that
    \[
        K^{\parens{L + 1}}\ket{\chi}
        = \parens{K^{\parens{L}}\ket{\psi}}\ket{\phi_{1}} 
            + \ket{\psi}\parens{\mu_{L}k_{L}\ket{\phi_{1}}}
    \]
    where we have written $K^{\parens{L + 1}} = K^{\parens{L}} + \mu_{L}k_{L}$ with $\mu_{L} \in \set{C}$. Now, because $\ket{\phi}$ is assumed to be an eigenstate of $k_{1}$, $\ket{\phi_{1}}$ is an eigenstate of $k_{L}$ and it follows that $\ket{\chi}$ is an eigenstate of $K^{\parens{L + 1}}$. Thus, the states on $\cll{S}^{\ast L}$ are all eigenstates of $H^{\parens{L}} + K^{\parens{L}}$ for all $L \ge 2$. Finally, by an argument analogous to that in \cref{theorem:simple-chain-fragmentation}, since $\cll{S}$ is exponential, $H^{\parens{L}} + K^{\parens{L}}$ is fragmented. 
\end{proof}

\subsection{Models}

In this subsection we analyse three known families of fragmented models, the pair-flip family, the Temperley-Lieb family, which is a subfamily of the pair-flip and the $t$-$J_{z}$-family. All these models are defined on chains and constructed from local terms acting on at most two sites and, therefore, suitable to study with the tools developed thus far.  

\subsubsection{Pair-Flip model}

The Pair-Flip (PF) models are a family of models defined on chains of $m$-level system whose Hamiltonian, for on a $L$-site chain, is given by \cite{Moudgalya-Motrunich2022, Caha-Nagaj18}
\begin{align}
\begin{split}
    H^{(m, L)}_{PF}
    \coloneqq &\sum_{i = 0}^{L - 2}\sum_{\alpha, \beta = 0}^{m - 1}
            \bracks{
                \lambda_{i}^{\alpha, \beta} \parens{\ket{\alpha\alpha}\bra{\beta\beta}}_{i}
                + h.c
            }
        %
        \\
        &+ \sum_{i = 0}^{L - 1}\sum_{\alpha = 0}^{m - 1} \mu_{i}^{\alpha} 
                \parens{
                    \ket{\alpha}\bra{\alpha}
                }_{i}
\end{split}
\end{align}
where $\lambda_{i}^{\alpha, \beta}$ and $\mu_{i}^{\alpha}$ are arbitrary complex parameters. The $m$ states of the model are typically represented by colored dots:
\[
    \ket{0}
    \eqqcolon \ket{
        \,\tikz[baseline = -0.5ex] \draw (0, 0) node[dot = green!80!black] {};\,
    },
    \qquad
    \ket{1}
    \eqqcolon \ket{
        \,\tikz[baseline = -0.5ex] \draw (0, 0) node[dot = yellow] {};\,
    },
    \qquad
    \ket{2}
    \eqqcolon \ket{
        \,\tikz[baseline = -0.5ex] \draw (0, 0) node[dot = blue!70!white] {};\,
    }
    \qquad
    \cdots
\]
and two-site states of same color by dimers:
\[
    \ket{00}
    = \ket{
        \tikz[baseline = -0.5ex] \draw (0, 0) pic {dimer = green!80!black};
    }
    \qquad
    \ket{11}
    = \ket{
        \tikz[baseline = -0.5ex] \draw (0, 0) pic {dimer = yellow};
    }
    \qquad
    \cdots
\]
As can be seen from the Hamiltonian, this model freely changes the color of dimers and leaves dots unchanged. Additionally, note that dots may freely \enquote{hop} over dimers, as shown by the following sequence of transitions:
\[
    \ket{
        \tikz[baseline = -0.5ex] {
            \draw (0.0, 0) node[dot = blue!70!white] {};
            \draw (0.4, 0) pic {dimer = green!80!black};
        }
    }
    \leftrightarrow \ket{
        \tikz[baseline = -0.5ex] {
            \draw (0.0, 0) node[dot = blue!70!white] {};
            \draw (0.4, 0) pic {dimer = blue!70!white};
        }
    }
    = \ket{
        \tikz[baseline = -0.5ex] {
            \draw (0.0, 0) pic {dimer = blue!70!white};
            \draw (0.8, 0) node[dot = blue!70!white] {};
        }
    }
    \leftrightarrow \ket{
        \tikz[baseline = -0.5ex] {
            \draw (0.0, 0) pic {dimer = green!80!black};
            \draw (0.8, 0) node[dot = blue!70!white] {};
        }
    }
\]
and also that all configurations of non crossing dimers are connected with each other:
\begin{align*}
    &\qquad\qquad \ket{
        \tikz[baseline = -0.5ex] {
            \draw (0.0, 0) pic { dimer arc = green!80!black and yellow};
        }
    }
    \leftrightarrow \ket{
        \tikz[baseline = -0.5ex] {
            \draw (0.0, 0) pic { dimer arc = green!80!black and green!80!black};
        }
    }
    \\[5pt]
    &= \ket{
        \tikz[baseline = -0.5ex] {
            \draw (0.0, 0) pic {dimer = green!80!black};
            \draw (0.8, 0) pic {dimer = green!80!black};
        }
    }
    \leftrightarrow \ket{
        \tikz[baseline = -0.5ex] {
            \draw (0.0, 0) pic {dimer = green!80!black};
            \draw (0.8, 0) pic {dimer = yellow};
        }
    }
    \leftrightarrow \ket{
        \tikz[baseline = -0.5ex] {
            \draw (0.0, 0) pic {dimer = yellow};
            \draw (0.8, 0) pic {dimer = yellow};
        }
    }
    \\[5pt]
    &\qquad\,\,\,\, = \ket{
        \tikz[baseline = -0.5ex] {
            \draw (0.0, 0) pic { dimer arc = yellow and yellow};
        }
    }
    \leftrightarrow \ket{
        \tikz[baseline = -0.5ex] {
            \draw (0.0, 0) pic { dimer arc = yellow and green!80!black};
        }
    }.
\end{align*}
These two observations show that every single state is dynamically connected to a state in which all dots are, for example, to the left. Since the dots can't change colors, this pattern of dots can be used to label the subspace of states dynamically connected to a given state, that is, the Krylov subspace to which it belongs \cite{Moudgalya-Motrunich2022}. In particular, we see that the PF model has $m\parens{m - 1}^{L - 1}$ frozen states in a $L$ site chain, those in which there are no dimers. All these states are computational states on the dot basis and, therefore, mutually orthogonal. Extending them to a basis provides us with a covering set of states for each chain size and with the required growth. Thus, we see that the PF models is fragmented.

Let us, alternatively, look at this model from the perspective of the previous results. First, note that because the parameters $\lambda_{i}^{\alpha, \beta}$ are allowed to depend on the dot states, this model consists of a sum of $m^{2} + m$ simple chain Hamiltonians as defined above. Explicitly, let $\hilb{h}$ denote the $m$-state Hilbert space of a single site and let $F^{\alpha, \beta}: \hilb{h}^{\otimes 2} \to \hilb{h}^{\otimes 2}$ be the operator $F^{\alpha, \beta} = \ket{\alpha\alpha}\bra{\beta\beta}$ and
\begin{equation}
    H^{\parens{\alpha, \beta, L}}
    \coloneqq \sum_{i = 0}^{L - 2} \lambda^{\alpha,\beta}_{i} F^{\alpha, \beta}_{i}
\end{equation}
the chain Hamiltonian on $L$ sites constructed from it. Similarly, let $N^{\alpha}: \hilb{h} \to \hilb{h}$ be the operator $N^{\alpha} = \ket{\alpha}\bra{\alpha}$ and 
\begin{equation}
    K^{\parens{\alpha, L}}
    \coloneqq \sum_{i = 0}^{L - 1} \mu^{\alpha}_{i} N^{\alpha}_{i}
\end{equation}
the chain Hamiltonian on $L$ sites constructed from it. In these terms, the pair-flip Hamiltonian on $L$ sites may be written as
\begin{equation}
    H^{\parens{m, L}}_{PF}
    = \sum_{\alpha, \beta = 0}^{m - 1} H^{\parens{\alpha, \beta, L}}
        + \sum_{\alpha = 0}^{m - 1} K^{\parens{\alpha, L}}.
\end{equation}

Now, the local terms $F^{\alpha, \beta}$ from which the Hamiltonian is constructed are all projectors. For $0 \le \alpha, \beta \le m - 1$, the kernel of $F^{\alpha, \beta}$ is the subspace generated by the set $\cll{S}^{\beta} \coloneqq \defset{\ket{\gamma\delta} \in \hilb{h}^{\otimes 2} \mid \parens{\gamma \neq \beta} \lor \parens{\delta \neq \beta}}$. It is clear that the kernels of all the operators $F^{\alpha, \beta}$ simultaneously intersect at a subspace, $\hilb{s}$, spanned by the set $\cll{S} \coloneqq \defset{\ket{\gamma\delta} \in \hilb{h}^{\otimes 2} \mid \gamma \neq \delta}$. In particular, we note that all states in $\cll{S}$ are mutually orthogonal product eigenstates of all $F^{\alpha, \beta}$ simultaneously. 

We can apply the previous results to $\cll{S}$. For the case $m = 3$, we can write
\begin{equation}
    \cll{S}
    = \defset{\ket{01}, \ket{02}, \ket{10}, \ket{12}, \ket{20}, \ket{21}}.
\end{equation}
Taken in this order, the corresponding compatibility matrix is given by
\begin{equation}
    C 
    = \begin{pmatrix}
        0 & 0 & 1 & 0 & 1 & 0 \\
        0 & 0 & 1 & 0 & 1 & 0 \\
        1 & 0 & 0 & 0 & 0 & 1 \\
        1 & 0 & 0 & 0 & 0 & 1 \\
        0 & 1 & 0 & 1 & 0 & 0 \\
        0 & 1 & 0 & 1 & 0 & 0 \\
    \end{pmatrix}.
\end{equation}
The absolute value of the largest eigenvalue of this matrix is $\abs{\lambda_{\max}} = 2$. By \cref{theorem:number-states-lower-bound}, this means that the set $\cll{S}$ produces, for a $L$-site chain, at least $2^{L - 2}$ product states. The exact number, given previously, being $3.2^{L - 1} = 2^{L} + 2^{L - 1}$. By noting that the single-site term in the $PF$ Hamiltonian is diagonal in the dot basis, \cref{theorem:general-and-single-chain-fragmentation} tells us that the PF model is indeed fragmented. 

Additionally, it is interesting to note that the set $\cll{S}$ is made up of pairs of states. The pairs $\defset{\ket{01}, \ket{10}}$, $\defset{\ket{02}, \ket{20}}$ and $\defset{\ket{12}, \ket{21}}$. The states in each of these pairs are permutations of the other. This structure ensures a mutual compatibility between them. In particular, we note that the operators $F^{\alpha, \beta}$ are invariant under such permutations. 

\subsubsection{Temperley-Lieb model}

The Temperley-Lieb (TL) models are a family of models on a chain of $m$-level systems given, on a $L$-site chain, by the Hamiltonian \cite{Moudgalya-Motrunich2022}
\begin{align}
\begin{split}
    H^{(m, L)}_{TL}
    \coloneqq &\sum_{i = 0}^{L - 2} J_{i} \bracks[\Bigg]{
        \sum_{\alpha, \beta = 0}^{m - 1} \parens{\ket{\alpha\alpha}\bra{\beta\beta}}_{i}
    }
\end{split}
\end{align}
where $J_{i}$ are arbitrary complex parameters. Some Hamiltonians in these models have been studied previously \cite{Read-Saleur2007, Barber-Batchelor1989, Batchelor-Barber1990, Aufgebauer-Klümper2010}. We are interested in this family of models in the context of fragmentation, specially noting that it is a subfamily of that of pair-flip models, one in which the parameters depend only on the site.

We note that the TL Hamiltonians may be written as chain Hamiltonians constructed from a single two-site term, $L: \hilb{h}^{\otimes 2} \to \hilb{h}^{\otimes 2}$, given by:
\begin{equation}
    L
    \coloneqq \sum_{\alpha, \beta = 0}^{m - 1} \parens{\ket{\alpha\alpha}\bra{\beta\beta}}.
\end{equation}
This operator is a projection onto the maximally entangled state
\begin{equation}
    \ket{\Psi}
    \coloneqq \sum_{\alpha = 0}^{m - 1} \ket{\alpha \alpha}.
\end{equation}
The kernel of this operator contains the subspace spanned by the set $\cll{S} \coloneqq \defset{\ket{\alpha\beta} \in \hilb{h}^{\otimes 2} \mid \alpha \neq \beta}$ which is the intersection of the kernels of all operators which make up the general pair-flip family. The remaining part of the kernel of $L$ is spanned by states of the form $\ket{\alpha\alpha} - \ket{\beta\beta}$ for $\beta \neq \alpha$ and fixed $\alpha$. As expected by virtue of being a subfamily of PF models, the fact that the kernel of $L$ contains $\cll{S}$ is enough to show that the Temperley-Lieb models are all fragmented.

Additionally, as was pointed out previously, we may say that the models in this family are actually more fragmented than a general model of the PF family in that they contain a greater number of fragments. More concretely, let us consider a TL Hamiltonian for $m = 4$ and write the dot basis as $\cll{B} \coloneqq \defset{\ket{\alpha}, \ket{\beta}, \ket{\gamma}, \ket{\delta}}$. Starting from the state $\ket{\psi} \in \hilb{h}^{\otimes 2}$ given by $\ket{\psi^{\parens{2}}} = \ket{\alpha\alpha} - \ket{\beta\beta}$ observe that it belongs to the kernel of $L$. One extension of this state is the one given by $\ket{\psi^{\parens{3}}} \coloneqq \ket{\alpha\alpha\delta} - \ket{\beta\beta\delta}$. Because both $\ket{\alpha\delta}$ and $\ket{\beta\delta}$ also belong to the kernel of $L$, $\ket{\psi^{\parens{3}}}$ is an eigenstate of $H^{\parens{3}}_{TL}$. We can then keep extending this state by tensoring it with some single-site state different from the last one to produce eigenstates for the TL Hamiltonian on larger chains in a manner analogous to that used for the pair-flip model. 

Because it involves non product states, the compatibility matrix formalism cannot be used to determined the exact number of frozen states that can be obtained this way. But it is fairly direct to see that, starting from $\ket{\psi^{\parens{2}}}$ we may obtain, at least, $2.3^{L - 3}$ such states. Also because of the presence of entangled states, Ref. \cite{Moudgalya-Motrunich2022} referred to the Temperley-Lieb models as exhibiting quantum fragmentation, that is, fragmentation in a basis with non product states.

\subsubsection{$t-J_{z}$ model}

The $t$-$J_{z}$ model on a $L$-site chain is given by the following Hamiltonian \cite{Moudgalya-Motrunich2022}:
\begin{align}
\begin{split}
    H^{\parens{L}}_{t{-}J_{z}}
    \coloneqq &\sum_{i = 0}^{L - 2} \bracks[\big]{
        -t_{i} 
            \sum_{\sigma} \parens{
                \aopi{i, \sigma}\copi{i + 1, \sigma}
                + h.c
            }
        %
        + J^{z}_{i} 
                S^{z}_{i}S^{z}_{i + 1}
    }
    \\
    &\qquad+ \sum_{i = 0}^{L - 1} \bracks[\big]{
        h_{i}S^{z}_{i} + g_{i}\parens{S^{z}_{i}}^{2}
    }
\end{split}
\end{align}
where $t_{i, j}$, $J^{z}_{i}$, $h_{i}$ and $g_{i}$ are arbitrary complex parameters and where
\begin{align}
\begin{split}
    S^{z}_{i} 
    &\coloneqq \copi{i, \uparrow}\aopi{i, \uparrow}
        - \copi{i, \downarrow}\aopi{i, \downarrow}
    \\
    \aopi{i, \sigma}
    & \coloneqq \aop{i, \sigma} \parens{
        1 - \cop{i, -\sigma}\aop{i, -\sigma}
    }
\end{split}
\end{align}
with $\sigma$ being a spin variable, $\sigma \in \defset{\uparrow, \downarrow}$, $-\sigma$ being the opposite spin to $\sigma$ and $\cop{i, \sigma}$ and $\aop{i, \sigma}$ being the usual fermionic creation and annihilation operators respectively. Note that, due to the presence of the projector $1 - \cop{i, -\sigma}\aop{i, -\sigma} = 1 - n_{i, -\sigma}$ in the definition of the fermionic operators in the Hamiltonian, double occupation of any site in the chain is prohibited and we are effectively working with a three state system where each site is either empty or occupied by a single spin $\sigma$.

Let $\hilb{h}$ be the three dimensional Hilbert space of a single site of this model and let $T: \hilb{h}^{\otimes 2} \to \hilb{h}^{\otimes 2}$ be the hopping term:
\begin{equation}
    T
    \coloneqq \sum_{\sigma} \parens{
        \aopi{0, \sigma}\copi{1, \sigma} + \copi{0, \sigma}\aopi{1, \sigma}
    }.
\end{equation}
The only transitions allowed by this term are of the form
\begin{equation}
    \ket{{\uparrow}\, 0} \leftrightarrow \ket{0 \, {\uparrow}}
    \quad\text{and}\quad
    \ket{{\downarrow} \, 0} \leftrightarrow \ket{0 \, {\downarrow}}.
\end{equation}
This implies, in particular, that a state in which each site of the chain is occupied is a frozen states and since each site may be occupied either by an up or down spin, there are $2^{L}$ such sites. It is easily seen that such states are mutually orthogonal and can be extended into a basis to obtain a covering set of states. Thus, we stablish that the $t$-$J_{z}$ model is fragmented.

More formally, the $t$-$J_{z}$ Hamiltonian may be seem as a sum of four chain Hamiltonians. First, the one generated from the hopping term:
\begin{equation}
    H^{\parens{t, L}}
    = -\sum_{i = 0}^{L - 2} t_{i} T_{i}.
\end{equation}
Secondly, defining $V: \hilb{h}^{\otimes 2} \to \hilb{h}^{\otimes 2}$ by $V = S^{z}_{0}S^{z}_{1}$ we have:
\begin{equation}
    H^{\parens{z, L}}
    = \sum_{i = 0}^{L - 2} J^{z}_{i} V_{i}.
\end{equation}
And then, we have two chain Hamiltonians constructed from the single site terms $S^{z}$ and $\parens{S^{z}}^{2}$ which we will denote by $K^{\parens{1, L}}$ and $K^{\parens{2, L}}$. In these terms:
\begin{equation}
    H^{\parens{L}}_{t{-}J_{z}}
    = H^{\parens{t, L}} + H^{\parens{z, L}} + K^{\parens{1, L}} + K^{\parens{2, L}}.
\end{equation}

Now, observe that $V$ is diagonal in the $z$ basis and that the kernel of $T$ is spanned by the set 
\begin{equation}
    \cll{S}
    \coloneqq \defset{
        \ket{{\uparrow}{\uparrow}},
        \ket{{\uparrow}{\downarrow}},
        \ket{{\downarrow}{\uparrow}},
        \ket{{\downarrow}{\downarrow}},
        \ket{00}
    }.
\end{equation}
Note that all these states are also eigenstates of $V$. The compatibility matrix associated with them, taken in the given order, is:
\begin{equation}
    C 
    = \begin{pmatrix}
        1 & 0 & 1 & 0 & 0 \\
        1 & 0 & 1 & 0 & 0 \\
        0 & 1 & 0 & 1 & 0 \\
        0 & 1 & 0 & 1 & 0 \\
        0 & 0 & 0 & 0 & 1 \\
    \end{pmatrix}.
\end{equation}
The absolute value of its largest eigenvalue is $\abs{\lambda_{\max}} = 2$. By \cref{theorem:number-states-lower-bound}, this means that $\cll{S}$ produces, for a $L$ site chain, at least $2^{L}$ product states, agreeing with the previous argument. Noting, as in the case of the PF model, that the single-site terms are diagonal in the chosen basis, it follows from \cref{theorem:general-and-single-chain-fragmentation} that the $t$-$J_{z}$ model is fragmented. 

Finally, note that as in the case of the pair-flip model, the set $\cll{S}$ has a particular structure. It contains a pair $\defset{\ket{{\uparrow}{\downarrow}}, \ket{{\downarrow}{\uparrow}}}$ of states which are permutations of one another and then states which are invariant under such permutations. Accordingly, observe that both $T$ and $V$ are invariant under such permutations.

\section{Discussion}
\label{sec:discussion}

In this section we discuss two notable aspects of the models analyzed thus far and what role they play in the fragmentation of a given system. The first aspect is that the models exhibit large eigenspaces, typically the kernel, from which a good number of mutually orthogonal product eigenstates may be taken, making it possible for the hypothesis of \cref{theorem:general-chain-fragmentation} to be satisfied. The second aspect is that a sort of permutation invariance seems to be present in these models, ensuring a certain degree of compatibility between them.

These two aspects are complementary in a sense. The existence of large eigenspaces may contribute to the existence of a number of mutually orthogonal product eigenstates but does not guarantee any compatibility between them. On the other hand, this permutation transformation ensures some compatibility, but does not guarantee their existence nor orthogonality between them.

\subsection{Large eigenspaces}

\Cref{theorem:simple-chain-fragmentation,theorem:general-chain-fragmentation} both rely on the existence of an exponential set of product eigenstates. Perhaps the most basic requirement we can make to ensure the existence of such a set is simply to require the existence of many product eigenstates for the local term. This increases the likelihood of having compatible eigenstates and, as a consequence, the likelihood of the compatibility matrix associated with them having an eigenvalue greater then one and of it not being nilpotent. 

Let $\hilb{h}$ be a $d$-dimensional Hilbert space. If we are given a self-adjoint operator, $h: \hilb{h}^{\otimes 2} \to \hilb{h}^{\otimes 2}$, on it. Generically, we expect that the eigenvectors of $h$ will not be product states. However, if we require that $h$ possesses a \enquote{large} eigenspace, then we can guarantee the existence of product eigenstates. More formally, we rely on the following theorem from Ref \cite{Parthasarathy2004}:

\begin{theorem}
    \label{theorem:maximal-dimension-entangled}
    Let $\hilb{h}$ be an $d$-dimensional Hilbert space, $L \in \set{N}$, $L \ge 1$ and $\hilb{H} \coloneqq \hilb{h}^{\otimes L}$ the $L$-site chain Hilbert space associated with $\hilb{h}$. Define $B: \set{N} \cartprod \set{N} \to \set{N}$ by $B\parens{d, L} = d^{L} - Ld + L - 1$. Given a subspace $\hilb{S} \subseteq \hilb{H}$, if $\dim{\hilb{S}} > B\parens{d, L}$ then $\hilb{S}$ contains a product state.
\end{theorem}

Essentially, this theorem tells us that the dimension of a maximally entangled subspace, that is, one without product states, of a given tensor product of a finite number of Hilbert spaces is bounded above. We note that we presented a particular case in which all the Hilbert spaces are  equal. This need not be the case as shown in Ref \cite{Parthasarathy2004}. This result can be extended to guarantee a set of mutually orthogonal product states:
\begin{theorem}
    \label{theorem:maximal-dimension-excess}
    Let $\hilb{h}$ be an $d$-dimensional Hilbert space, $L \in \set{N}$, $L \ge 1$ and $\hilb{H} \coloneqq \hilb{h}^{\otimes L}$ the $L$-site chain Hilbert space associated with $\hilb{h}$. Define $B: \set{N} \cartprod \set{N} \to \set{N}$ by $B\parens{d, L} = d^{L} - Ld + L - 1$. Given a subspace $\hilb{S} \subseteq \hilb{H}$, if $\dim{\hilb{S}} = B\parens{d, L} + r$ for $r \in \set{N}$, then $\hilb{S}$ contains at least $r$ mutually orthogonal product states.
\end{theorem}
\begin{proof}
    We proceed by induction on $r$. The cases for $r = 0$ and $r = 1$ follow immediately from \cref{theorem:maximal-dimension-entangled}. Suppose the result holds for some $r > 1$ and consider the case for $r + 1$. In this case, because $\dim \hilb{S} = B\parens{d, L} + r + 1$, it has, by \cref{theorem:maximal-dimension-entangled} a product state, $\ket{\psi}$. Let $\hilb{R} \coloneqq \bracks{\linspan{\ket{\psi}}}^{\perp}$, the orthogonal complement, in $\hilb{S}$, of the subspace spanned by $\ket{\psi}$. Note that $\hilb{R} \subset \hilb{S} \subset \hilb{H}$ and $\dim \hilb{R} = B\parens{d, L} + r$. By the induction hypothesis, then, $\hilb{R}$ contains $r$ mutually orthogonal product states, $\ket{\psi^{\parens{i}}}$ for $0 \le i \le r - 1$. Additionally, because $\hilb{R}$ is orthogonal to $\linspan{\ket{\psi}}$, $\ket{\psi}$ is orthogonal to all states $\ket{\psi^{\parens{i}}}$. Hence, $\hilb{S}$ contains $r + 1$ mutually orthogonal product states. 
\end{proof}
    
Applying this result to a subspace of $\hilb{h}^{\otimes 2}$ which is an eigenspace of some $2$-local term results in a set of mutually orthogonal eigenstates if the dimension of the given eigenspace is large enough. While it does not guarantee that the set of such product eigenstates is exponential, the larger this set is, higher the likelihood of it possessing adequately compatible eigenstates.  

More concretely, let us explore some minimal possibilities. Let $\hilb{h}$ be a $d$-dimensional Hilbert space, $h: \hilb{h}^{\otimes 2} \to \hilb{h}^{\otimes 2}$ a $2$-local term and $\hilb{s} \subseteq \hilb{h}$ an eigenspace of $h$. We consider the cases where $\dim \hilb{s}$ guarantees us one, two and tree product eigenstates and show that, relying only on this bound and \cref{theorem:number-extended-states}, three eigenstates is the minimum we need to guarantee fragmentation.

First, suppose $\dim \hilb{s}$ is such that we are guaranteed only one product eigenstate of $h$, $\ket{\psi}$. The only meaningful possibility, in this case, is if $\ket{\psi}$ is self-compatible, in which case we have $\ket{\psi} = \ket{\phi\phi}$ for some $\ket{\phi} \in \hilb{h}$. The compatibility matrix associated with this singleton set has only one entry with value one. It is not nilpotent. It is evident that $\ket{\psi}$ may be extended by itself an arbitrary number of times to form an product eigenstate for the chain Hamiltonian constructed from $h$ for each chain size, but we have only one state in each case.
    
Now, suppose that $\dim \hilb{s}$ guarantees us two product eigenstates, $\ket{\psi}$ and $\ket{\phi}$. There are, essentially, three meaningful possibilities for the compatibility relation among these states. 

First, both states may be self compatible, in which case neither can be compatible with the other as that would imply they are equal. The compatibility matrix in this case is simply the $2 \times 2$ identity matrix and it can be readily verified, from \cref{theorem:number-extended-states} that it produces, for each chain size, two product eigenstates of the corresponding chain Hamiltonian constructed from $h$. 

Second, one state is self compatible and also compatible with the other or vice-versa. From the definition of compatibility, we again have a restriction. If $\ket{\psi}$ is the self-compatible state and either $\ket{\psi} \prec \ket{\phi}$ or $\ket{\phi} \prec \ket{\psi}$, then $\ket{\phi}$ cannot be self compatible, otherwise it would equal $\ket{\psi}$. Similarly, we cannot have both $\ket{\psi} \prec \ket{\phi}$ and $\ket{\phi} \prec \ket{\psi}$. Labeling $\ket{\psi}$ by the index zero and $\ket{\phi}$ by the index one, there are four such possibilities represented by the following compatibility matrices:
\begin{equation}
    \begin{pmatrix}
        1 & 1 \\
        0 & 0 \\
    \end{pmatrix},
    \quad
    \begin{pmatrix}
        1 & 0 \\
        1 & 0 \\
    \end{pmatrix},
    \quad
    \begin{pmatrix}
        0 & 0 \\
        1 & 1 \\
    \end{pmatrix}
    \quad\text{and}\quad
    \begin{pmatrix}
        0 & 1 \\
        0 & 1 \\
    \end{pmatrix}
\end{equation}
Noting that all these matrices are idempotent, it follows, from \cref{theorem:number-extended-states}, that all these cases also produce only two product eigenstates of the chain Hamiltonian for each chain size.

Third, we may have $\ket{\psi} \prec \ket{\phi}$ and $\ket{\phi} \prec \ket{\psi}$ which would imply that, if $\ket{\psi} = \ket{\chi_{0}\chi_{1}}$ for $\ket{\chi_{0}}, \ket{\chi_{1}} \in \hilb{h}$, then $\ket{\phi} = \ket{\chi_{1}\chi_{0}}$. The compatibility matrix associated to this set of eigenstates is
\begin{equation}
    C = \begin{pmatrix}
        0 & 1 \\
        1 & 0 \\
    \end{pmatrix}.
\end{equation}
This matrix squares to the identity and, by \cref{theorem:number-extended-states}, it also produces only two eigenstates of the chain Hamiltonian for each chain size.

Finally, if $\dim \hilb{s}$ is such that we can guarantee three product eigenstates, $\ket{\psi^{\parens{0}}}, \ket{\psi^{\parens{1}}}$ and $\ket{\psi^{\parens{2}}}$, then we now have a possibility of fragmentation. Consider the possible compatibility matrix
\begin{equation}
    \label{eq:three-state-exponential}
    C = \begin{pmatrix}
        1 & 1 & 0 \\
        0 & 0 & 1 \\
        1 & 1 & 0 \\
    \end{pmatrix}.
\end{equation}
This matrix corresponds to the case where $\ket{\psi^{\parens{0}}} = \ket{\chi\chi}$, $\ket{\psi^{\parens{1}}} = \ket{\zeta\chi}$ and $\ket{\psi^{\parens{2}}} = \ket{\chi\zeta}$ for $\ket{\chi}, \ket{\zeta} \in \hilb{h}$. Its greatest eigenvalue, by absolute value, is the golden ratio, $\varphi \approx 1.618$. By \cref{theorem:simple-chain-fragmentation}, then, this chain system is fragmented. We note, however, that there are sets of three eigenstates which are not exponential. For exemple, the one in which every state is compatible with itself.

\subsection{Cyclic permutation invariance}

Beyond the existence of product eigenstates, the next condition we need satisfied is that these eigenstates are suitably compatible. That is, that they form an exponential set of states. In this section we explore one way to ensure some compatibility among eigenstates. Note the following proposition:
\begin{proposition}
    \label{prop:c2-orbit-compatability}
    Let $C$ be a $n \times n$ matrix with entries taken from $\defset{0, 1}$. If any of the following conditions is satisfied:
    \begin{enumerate}

        \item $C_{ii} = 1$ for some $0 \le i \le n - 1$.

        \item $C_{ij} = 1 = C_{ji}$ for some $0 \le i, j \le n - 1$.
        
    \end{enumerate}
    Then $C$ is not nilpotent.
\end{proposition}
\begin{proof}
    For the first case, we show that for all $m > 0$, $\parens{C^{m}}_{ii} \ge 1$. This is true for $C$ and if it is true for some $m > 1$, then 
    \[
        \parens{C^{m + 1}}_{ii}
        = \sum_{j = 0}^{n - 1} \parens{C^{m}}_{ij} C_{ji}
        > \sum_{\substack{j = 0\\j \neq i}}^{n - 1} \parens{C^{m}}_{ij} C_{ji}
        > 0.
    \]
    For the second case, we proceed similarly. Observe that the given condition implies that $\parens{C^{2}}_{ii} \ge 1$, from which follows that $\parens{C^{3}}_{ij} > 1$ and so on. So, let us suppose that, for $m > 1$, $\parens{C^{2m - 1}}_{ij} > 1$. It follow that:
    \[
        \parens{C^{2m + 1}}_{ij}
        = \sum_{k = 0}^{n - 1} \parens{C^{2m}}_{ik} C_{ki}
        > \sum_{\substack{k = 0\\k \neq j}}^{n - 1} \parens{C^{2m}}_{ij} C_{ji}
        > 0.
    \]
\end{proof}

Let $\hilb{h}$ be a $d$-dimensional Hilbert space. If we are given some set $\cll{S} \subset \hilb{h}^{\otimes 2}$ of product states and consider the associated compatibility matrix, $C$. If $C$ satisfy any of the conditions of the above proposition, then $\cll{S}$ is able to product product states for every chain size. Furthermore, the first condition amounts to saying that there exists $\ket{\psi} \in \cll{S}$ such that $\ket{\psi} = \ket{\chi\chi}$ for some $\ket{\chi} \in \hilb{h}$. The second condition amounts to saying that there exists $\ket{\psi}, \ket{\chi} \in \cll{S}$ such that $\ket{\psi} = \ket{\chi\zeta}$ and $\ket{\phi} = \ket{\zeta\chi}$ for some $\ket{\chi}, \ket{\zeta} \in \hilb{h}$. These conditions over the states of $\cll{S}$ can be viewed under the light of group theory.

\begin{definition}
    \label{def:two-cyclic-action}
    Let $\hilb{h}$ be a $d$-dimensional and let $\group{C}_{2} \coloneqq \langle g \mid g^{2} = e \rangle$ be the two element cyclic group. The action $\cdot: \group{C}_{2} \cartprod \hilb{h}^{\otimes 2} \to \hilb{h}^{\otimes 2}$ of $\group{C}_{2}$ on $\hilb{h}^{\otimes 2}$, given by
    \[
        g \cdot \ket{\psi_{0}\psi_{1}}
        = \ket{\psi_{1}\psi_{0}}
    \]
    shall be called the cyclic action on $\hilb{h}^{\otimes 2}$.  
\end{definition}

The cyclic action gives an alternative way to characterize mutual compatibility between product states:
\begin{proposition}
    \label{prop:two-cyclic-action-compatibility}
    Let $\hilb{h}$ be a $d$-dimensional and $\cdot$ the cyclic action of $\group{C}_{2}$ on $\hilb{h}^{\otimes 2}$. Given product states $\ket{\psi}, \ket{\phi} \in \hilb{h}^{\otimes 2}$, they are mutually compatible if, and only if, $\defset{\ket{\psi}, \ket{\phi}}$ is a $\group{C}_{2}$-orbit under the cyclic action.
\end{proposition}
\begin{proof}
    By definition of compatibility, if $\ket{\psi} \prec \ket{\phi}$ and $\ket{\phi} \prec \ket{\psi}$, then we have that $\ket{\psi} = \ket{\alpha\beta}$ and $\ket{\phi} = \ket{\beta\alpha}$ for states $\ket{\alpha}, \ket{\beta} \in \hilb{h}$. It follows that $g \cdot \ket{\psi} = \ket{\phi}$ and $g \cdot \ket{\phi} = \ket{\psi}$. That is, $\defset{\ket{\psi}, \ket{\phi}}$ is a $\group{C}_{2}$-orbit. Note that it is possible to have $\ket{\psi} = \ket{\phi}$. On the other hand, if $\defset{\ket{\psi}, \ket{\phi}}$ is a $\group{C}_{2}$-orbit under $\cdot$, it must hold that $g \cdot \ket{\psi} = \ket{\phi}$ and $g \cdot \ket{\phi} = \ket{\psi}$. By definition of the cyclic action and the fact that the states are assumed product, it follows that they must be mutually compatible. 
\end{proof}

This result ensures that if we are given a set of product states which contains any $\group{C}_{2}$-orbit then it satisfies one of the conditions of \cref{prop:c2-orbit-compatability} and, therefore, is able to produce product states for any chain size. Additionally, using the language of the cyclic action it is seen that compatibility comes in pairs:
\begin{proposition}
    \label{prop:compatibility-orbit-pairs}
    Let $\hilb{h}$ be a $d$-dimensional and $\cdot$ the cyclic action of $\group{C}_{2}$ on $\hilb{h}^{\otimes 2}$. Given product states $\ket{\psi}, \ket{\phi} \in \hilb{h}^{\otimes 2}$, we have that $\ket{\psi} \prec \ket{\phi}$ if, and only if, $g \cdot \ket{\phi} \prec g \cdot \ket{\psi}$. 
\end{proposition}
\begin{proof}
    For the direct implication, note that, by definition of compatibility, $\ket{\psi} \prec \ket{\phi}$ implies that $\ket{\psi} = \ket{\alpha\beta}$ and $\ket{\phi} = \ket{\beta\gamma}$ for $\ket{\alpha}, \ket{\beta}, \ket{\gamma} \in \hilb{h}$. It follows that $g \cdot \ket{\psi} = \ket{\beta\alpha}$ and $g \cdot \ket{\phi} = \ket{\gamma\beta}$. Hence $g \cdot \ket{\phi} \prec g \cdot \ket{\psi}$. For the reverse, it is enough to note that $g^{2} = e$ where $e \in \group{C}_{2}$ is the group identity.
\end{proof}

These results are particularly relevant if we are given a local term $h: \hilb{h}^{\otimes 2} \to \hilb{h}^{\otimes 2}$ which is equivariant under the cyclic action. In this case, whenever $\ket{\psi}$ is an eigenstate of $h$, so must be $g \cdot \ket{\psi}$ and we obtain two states which are mutually compatible. Furthermore if we are given two compatible eigenstates which do not belong to the same $\group{C}_{2}$-orbit, then we have a great chance of the system being fragmented.  

More concretely, let $\ket{\psi}, \ket{\phi} \in \hilb{h}^{\otimes 2}$ be two distinct product eigenstates of $h$ such that $\ket{\psi} \prec \ket{\phi}$ and $\ket{\phi} \neq g \cdot \ket{\psi}$. If $h$ is equivariant under the cyclic action, then both $g \cdot \ket{\psi}$ and $g \cdot \ket{\phi}$ are also product eigenstates. We have four possibilities regarding the orbits of these states. If both possess only one element, then the compatibility matrix associated with $\cll{S} \coloneqq \defset{\ket{\psi}, g \cdot \ket{\psi}, \ket{\phi}, g \cdot \ket{\phi}}$ is the identity and the chain system constructed from $h$ is not fragmented. If one of them possesses two elements, them we have two possibilities given by
\begin{equation}
    \begin{pmatrix}
        1 & 0 & 1 \\
        1 & 0 & 1 \\
        0 & 1 & 0 \\
    \end{pmatrix}
    \quad\text{and}\quad
    \begin{pmatrix}
        0 & 1 & 0 \\
        1 & 0 & 1 \\
        1 & 0 & 1 \\
    \end{pmatrix}.
\end{equation}
The absolute value of the greatest eigenvalue of both these matrices coincide $\abs{\lambda_{\max}} = \varphi \approx 1.618$, the golden ratio. From \cref{theorem:general-chain-fragmentation} it follows that the system constructed from $h$ is fragmented if all these eigenstates are mutually orthogonal. Finally, if both orbits posses two elements, the associated compatibility matrix is
\begin{equation}
    \begin{pmatrix}
        0 & 1 & 0 & 0 \\
        1 & 0 & 0 & 1 \\
        1 & 0 & 0 & 1 \\
        0 & 0 & 1 & 0 \\
    \end{pmatrix}
\end{equation}
and the absolute value of its greatest eigenvalue is $\abs{\lambda_{\max}} = \sqrt{2}$. Meaning that in the case, the chain system obtained from $h$ is also fragmented if the eigenstates are mutually orthogonal. 

We observe, then, that the equivariance of the local term, $h$, greatly increases our chances of having a fragmented system. Having only two compatible eigenstates, in three out of the four possibilities, the system ends up being fragmented so long the states and their permutations are mutually orthogonal. Note that this will be the case if the eigenstates are computational states in a given basis. This happens in the pair-flip and $t$-$J_{z}$ model.

Finally, we observe that both the pair-flip and $t$-$J_{z}$ are not, in general, equivariant under the cyclic action since the parameters of the one-site terms are allowed to depend on the site in which they act. However, the two site terms in both models are invariant under permutations, providing us with a convenient set of states which happens to also be made up of eigenstates of the single site terms. That is, it is not necessary to require equivariance of all the local terms.

\section{Chain Hamiltonians with $l$-site interactions}
\label{sec:chain-general-interaction}

In this section we extend the results in \cref{sec:two-site-interaction-chain} to cases in which the chain Hamiltonian is constructed from local terms which act on a arbitrary but finite number of contiguous sites and in which they are constructed from local terms acting on different number of sites. The essential step is generalizing the notion of compatibility among product states. Once this is done, the already stated results follow from this more general notion.

\subsection{Generalized compatibility and fragmentation}
\label{subsec:generalized-compatibility-fragmentation}

The definition of compatibility, \cref{def:compatibility}, applies to product states on chains of arbitrary size but is aimed at the construction of product states from a set of two-site states. To generalize this construction for a set of $l$-site states, for some finite $l \in \set{N}$, we define:

\begin{definition}
    \label{def:generalized-compatibility}
    Let $\hilb{h}$ be a $d$-dimensional Hilbert space. For each $l \in \set{N}$, $l > 1$, we define a relation, $\prec^{l}$, called $l$-compatibility between product states by $\ket{\psi} \prec^{l} \ket{\phi}$ holds, if, and only if, $\ket{\psi_{L - l + 1}\dotsc\psi_{L - 1}} = \ket{\phi_{0}\dotsc\phi_{l - 2}}$ for product states $\ket{\psi} \in \hilb{h}^{\otimes L}$ and $\ket{\phi} \in \hilb{h}^{\otimes L'}$ with $L, L' \ge l$. 
\end{definition}

Note that for $l = 1$, the relation $\prec^{1}$ would simply be the universal relation on $\hilb{h}$. Every state is compatible with every other. This is consistent in that any pair of single site state may be used to construct product states for chains of arbitrary size by means of the tensor product. Mirroring \cref{sec:two-site-interaction-chain} we define, further: 
\begin{definition}
    \label{def:generalized-extension-operation}
    Let $\hilb{h}$ be a $d$-dimensional Hilbert space and for each $l \in \set{N}$, $l > 1$, let $\ket{\psi} \in \hilb{h}^{\otimes L}$ and $\ket{\phi}^{\otimes L'}$ be product states with $L, L' \ge l$. If $\ket{\psi} \prec^{l} \ket{\phi}$, then we define an operation, $\ast^{l}$, among such product states, called $l$-extension, such that $\ket{\psi} \ast^{l} \ket{\phi}$ is given by
            \[
                \ket{
                    \psi_{0} \dotsc
                    \parens{\psi_{L - l + 1} = \phi_{0}}
                    \dotsc 
                    \parens{\psi_{L - 1} = \phi_{l - 2}}
                    \dotsc \phi_{L' - 1}
                }.
            \]
\end{definition}

\begin{definition}
    \label{def:generalized-iterated-set-extensions}
    Let $\hilb{h}$ be a $d$-dimensional Hilbert space, fix $l \in \set{N}$, $l > 1$ and let $\cll{S} \subset \hilb{h}^{\otimes l}$ a finite set of $l$-site product states. Let $\ast^{l}$ be the operation of $l$-extension. For each $L \in \set{N}$, $L \ge l$, we define recursively the sets $\cll{S}^{\ast^{l} L}$ given by: $\cll{S}^{\ast^{l} l} \coloneqq \cll{S}$ and, for $L > l$:
    \[
        \cll{S}^{\ast^{l} \parens{L + 1}}
        \coloneqq \cll{S}^{\ast^{l} L} \ast^{l} \cll{S}
        = \defset{
            \ket{\psi} \ast^{l} \ket{\phi} 
            \mid
            \ket{\psi} \in \cll{S}^{\ast^{l} L}, \ket{\phi} \in \cll{S}
        }.
    \]
\end{definition}

The construction of the sets $S^{\ast^{l} L}$, where $\cll{S}$ is some finite set of product states on $l$-sites, makes clear the need for the notion of $l$-compatibility. For example, suppose we are given a set $\cll{S}$ of suitably compatible three-site product states. If we were to use the previous notions of $2$-compatibility and $2$-extension to construct iterated extensions of the states in $\cll{S}$, we would find that the states in $\cll{S}^{\ast 2}$ would be five-site states. Those in $\cll{S}^{\ast 3}$, seven-site states and so on. That is, we would not be able to construct states for every chain size greater then three.

Finally, we can define a generalized compatibility matrix analogously to the original definition:

\begin{definition}
    \label{def:l-compatibility-matrix}
    Let $\hilb{h}$ be a $d$-dimensional Hilbert space, $l, n \in \set{N}$, $l \ge 1$, and $\cll{S} \coloneqq \defset{\ket{\psi^{\parens{i}}} \in \hilb{h}^{\otimes l} \mid 0 \le i \le n - 1}$ be a collection of $l$-site product states. The $n \times n$ matrix $C$ given by
    \[
        C_{ij}
        = \begin{cases}
            1 &\text{if $\ket{\psi^{\parens{j}}} \prec^{l} \ket{\psi^{\parens{i}}}$;}
            \\
            0 &\text{otherwise}
        \end{cases}
    \]
    is called the $l$-compatibility matrix associated with $\cll{S}$.
\end{definition}

Note that, as is the case with \cref{def:compatibility-matrix}, the $l$-compatibility matrix is simply a matrix representation of the relation $\prec^{l}$ restricted to a subset of its domain. 
Based on these generalized definitions, analogous forms of all the previous results concerning the compatibility matrix, \cref{prop:number-extended-states,prop:extension-nilpotency,theorem:number-extended-states,theorem:number-states-lower-bound} also hold. That is, the number of states that can be constructed from a given set of $l$-site product states can be obtained from the associated $l$-compatibility matrix and it is lower bounded by the spectral radius of the $l$-compatibility matrix. It follows that an analogous definition of exponential set, \cref{def:exponential-set-states}, also applies for these sets. The properties of the states constructed by $l$-extension from a given set of $l$-site states, given by \cref{prop:extend-states-eigenstates,prop:orthogonality-extended-states} also remain valid.

These results, taken together, allow us to generalize \cref{theorem:simple-chain-fragmentation,theorem:general-chain-fragmentation,theorem:general-and-single-chain-fragmentation}. However, as discussed along with \cref{theorem:general-and-single-chain-fragmentation}, when dealing with local terms acting on different number of sites, one cannot simply require that the given exponential set of states be composed of simultaneous eigenstates of all the local terms. Instead, they must be eigenstates of the local operators acting in all possible positions. More formally:
\begin{definition}
    \label{def:chain-eigenstates-local}
    Let $\hilb{h}$ be a $d$-dimensional Hilbert space, $h: \hilb{h}^{\otimes l} \to \hilb{h}^{\otimes l}$ a self-adjoint operator and $\ket{\psi} \in \hilb{h}^{\otimes m}$ a product state with $0 < l \le m$. We shall call $\ket{\psi}$ a local chain eigenstate of $h$ if, and only if, $\ket{\psi}$ is an eigenstate of $h_{i}$ for all $0 \le i \le m - l$. 
\end{definition}

As the name suggests, if a state $\ket{\psi}$ is a $m$-site local chain eigenstate of a $l$-local term $h$, with $l \le m$, then it is also an eigenstate of the chain Hamiltonian on $m$ sites constructed from $h$. Clearly, not all eigenstates of the chain Hamiltonian are local chain eigenstates. Now:
\begin{theorem}
    \label{theorem:general-l-chain-fragmentation}
    Let $\hilb{h}$ be a $d$-dimensional Hilbert space and  $\parens{h^{\parens{i}}: \hilb{h}^{\otimes l_{i}} \to \hilb{h}^{\otimes l_{i}}}_{i = 0}^{n}$ a finite set of self-adjoint operators each acting on $l_{i} \in \set{N}$, $l_{i} > 0$, sites and $H^{\parens{L}}$ the chain Hamiltonian on $L$ sites constructed from these terms. Let $l \coloneqq \max_{i} l_{i}$ and $\cll{S} \subset \hilb{h}^{\otimes l}$ be a finite set of product states. If
    \begin{itemize}
    
        \item $\cll{S}$ is exponential with respect to $l$-compatibility.

        \item All states in $\cll{S}$ are mutually orthogonal local chain eigenstates of the operators $h^{\parens{i}}$ for all $i$.
        
    \end{itemize}
    Then the family of systems $H^{\parens{L}}$ is fragmented. 
\end{theorem}

The proof of this theorem follows that of the previous ones. If the states in $\cll{S}$ are all local chain eigenstates of the given local operators, then their iterated extensions are also eigenstates of the chain Hamiltonian for any number of sites. This, then, guarantees a sufficient number of frozen states for each chain size and appropriate scaling behaviour. 

\subsection{Models}

In this subsection we analyse two more families of known fragmented models, the dipole-conserving family and the domain wall conserving family. The dipole-conserving models are, to our knowledge, the first models in which fragmentation was the focus of study. These models may include local terms acting on three or more sites. The domain wall conserving model is analogous to the dipole conserving and is defined with a local term acting on four sites. The fragmentation of both models can be suitably established with the generalized tools of this section.

\subsubsection{Dipole-conserving model}

The dipole-conserving models form a family of models in which the total charge or magnetization and the center-of-mass dipole moment are conserved. The simplest such model is a spin-1 chain with the following Hamiltonian \cite{Khemani-Hermele-Nandkishore2020, Sala-Rakovszky-Verresen-Knap-Pollmann2020, Moudgalya-Motrunich2022}
\begin{align}
\begin{split}
    H_{dip}^{\parens{L}}
    \coloneqq &\sum_{i = 0}^{L - 3} J_{i} 
        \bracks{
            S^{-}_{i}\parens{S^{+}_{i + 1}}^{2}S^{-}_{i + 2} + h.c
        }
    \\
    &+ \sum_{i = 0}^{L - 1} \bracks{
        h_{i}S^{z}_{i} + g_{i}\parens{S^{z}_{i}}^{2}
    }
\end{split}
\end{align}
where $S^{z}, S^{-}$ and $S^{+}$ are the usual operators associated with spin-1 particles, the z-component, lowering and raising operators. 

Let $\hilb{h}$ be the three-dimensional Hilbert space associated with a single spin-1 particle and consider the operator $P: \hilb{h}^{\otimes 3} \to \hilb{h}^{\otimes 3}$ given by
\begin{equation}
    \label{eq:dipole-main-term}
    P
    \coloneqq S^{-}_{0}\parens{S^{+}_{1}}^{2}S^{-}_{2} 
        + S^{+}_{0}\parens{S^{-}_{1}}^{2}S^{+}_{2}
\end{equation}
The only transitions allowed by this term are
\begin{align}
\begin{split}
    \ket{0{+}{-}} \leftrightarrow \ket{{+}{-}0},\
    &\quad 
    \ket{0{-}{+}} \leftrightarrow \ket{{-}{+}0},\
    \\
    \ket{0{+}0} \leftrightarrow \ket{{+}{-}{+}},\
    &\quad 
    \ket{0{-}{0}} \leftrightarrow \ket{{-}{+}{-}},\
\end{split}
\end{align}
where $+$, $0$ and $-$ denote, respectively, the spin-1 states with $S^{z} = +1, 0, -1$. The nineteen other computational states on the $z$-basis all belong to the kernel of $P$. 

Observe, in particular, that $P$ annihilates all states in which two adjacent sites are either in the state $\ket{{+}{+}}$ or $\ket{{-}{-}}$. This suggests that this model is fragmented because we can construct chain states composed only of blocks of such states in any order resulting in about $2^{\lfloor L/2 \rfloor}$ such frozen states.

More formally, consider the chain Hamiltonian constructed from $P$:
\begin{equation}
    H^{\parens{L}}
    \coloneqq \sum_{i = 0}^{L - 3} J_{i}P_{i}.
\end{equation}
The previous argument may be formalized by considering the following set of states 
\[
    \cll{S} 
    \coloneqq \defset{
        \ket{{+}{+}{+}},  
        \ket{{+}{+}{-}}, 
        \ket{{+}{-}{-}}, 
        \ket{{-}{-}{-}}, 
        \ket{{-}{-}{+}}, 
        \ket{{-}{+}{+}}
    }
\]
which allows us to construct, by extension, states made up of adjacent blocks of either $\ket{{+}{+}}$ or $\ket{{-}{-}}$. The associated compatibility matrix for $\cll{S}$ is given by
\begin{equation}
    C 
    = \begin{pmatrix}
        1 & 0 & 0 & 0 & 0 & 1 \\
        1 & 0 & 0 & 0 & 0 & 1 \\
        0 & 1 & 0 & 0 & 0 & 0 \\
        0 & 0 & 1 & 1 & 0 & 0 \\
        0 & 0 & 1 & 1 & 0 & 0 \\
        0 & 0 & 0 & 0 & 1 & 0 \\
    \end{pmatrix}.
\end{equation}
The absolute value of its greatest, by absolute value, eigenvalue is approximately $\abs{\lambda_{\max}} \approx 1.618$, the golden ration, which means that these states are enough to ensure that $H^{\parens{L}}$ is fragmented. If one consider the set of all nineteen computational states in the kernel of $P$ and its compatibility matrix, one obtains $\abs{\lambda_{\max}} \approx 2.2$ in accordance with Ref \cite{Khemani-Hermele-Nandkishore2020}. Finally, we note that all these states are made up of eigenstates of $S^{z}$ such that the full Hamiltonian, considering the terms built up from the single-site terms, is also fragmented. 

Finally, we point out that the dipole-conserving model is not limited only to the chain Hamiltonian constructed from $P$. Being defined by the simultaneous conservation of charge and dipole, it allows for terms which act on a greater number of sites. For example, the term \cite{Sala-Rakovszky-Verresen-Knap-Pollmann2020} $Q: \hilb{h}^{\otimes 4} \to \hilb{h}^{\otimes 4}$ given by
\begin{equation}
    Q
    \coloneqq S^{-}_{0}S^{+}_{1}S^{+}_{2}S^{-}_{3} 
        + S^{+}_{0}S^{-}_{1}S^{-}_{2}S^{+}_{3}
\end{equation}
is a four-site term which also conserves charge and dipole. By adding this term to $P$, that is, considering the Hamiltonian $H^{\parens{L}} + K^{\parens{L}}$ where $K^{\parens{L}}$ is the chain Hamiltonian constructed from $Q$, it is shown \cite{Khemani-Hermele-Nandkishore2020, Sala-Rakovszky-Verresen-Knap-Pollmann2020} that the model remains fragmented, though it passes from strong to weak fragmentation. 

\subsubsection{Domain wall conserving model}

The domain wall conseving models form for a family of models in which the total magnetization and number of domain walls are jointly conserved on a spin-1/2 chain. On $L$ sites the model is given by the following Hamiltonian \cite{Yang-Liu-Gorshkov-Iadecola2020}:
\begin{equation}
    H^{\parens{L}}_{dw}
    \coloneqq \sum_{i = 0}^{L - 4} \bracks{
        J_{i}P_{i}\parens{
            S^{+}_{i + 1}S^{-}_{i + 2}
            + S^{-}_{i + 1}S^{+}_{i + 2}
        }
        + \Delta_{i}S^{z}_{i}S^{z}_{i + 2}
    }
\end{equation}
where $S^{z}, S^{-}$ and $S^{+}$ are the usual operators associated with spin-1/2 particles, the z-component, lowering and raising operators, $P_{i} \coloneqq 1 + S^{z}_{i}S^{z}_{i + 3}$ is a projector onto configurations with matching spins and $J_{i}$ and $\Delta_{i}$ are arbitrary complex parameters.

Let $\hilb{h}$ be the Hilbert space associated with a single spin-1/2 particle and considere the operators $T: \hilb{h}^{\otimes 4} \to \hilb{h}^{\otimes 4}$ and $V: \hilb{h}^{\otimes 3} \to \hilb{h}^{\otimes 3}$ given by
\begin{equation}
    T \coloneqq P_{0}\parens{
            S^{+}_{1}S^{-}_{2}
            + S^{-}_{1}S^{+}_{2}
        }
    \quad\text{and}\quad
    V \coloneqq S^{z}_{0}S^{z}_{2}.
\end{equation}
In terms of these operators, we see that $H^{\parens{L}}$ is a sum of two chain Hamiltonians, the one generated by $T$:
\begin{equation}
    H^{\parens{T, L}}
    = \sum_{0}^{L - 4} J_{i}T_{i}
\end{equation}
and the one generated by
\begin{equation}
    H^{\parens{V, L}}
    = \sum_{0}^{L - 3} \Delta_{i}V_{i}
\end{equation}

Focusing first on the kinetic term, $T$, observe that due to the projector, it annihilates all four-site spin configurations in which the first and last spin are different. Of the remaining eight configurations, all but four are allowed. Denoting using $\ket{0}$ and $\ket{1}$ to denote, respectively, the eigenstates of $S^{z}$ with eigenvalue $\mp 1$, the only transitions allowed by $T$ are
\begin{equation}
    \ket{0100} \leftrightarrow \ket{0010}
    \quad\text{and}\quad
    \ket{1011} \leftrightarrow \ket{1101}.
\end{equation}
In particular, the kernel of $T$ is spanned by all the remaining twelve computational basis states. Consider, then, the following set:
\begin{equation}
    \cll{S} = \begin{Bmatrix}
        \ket{0000}, &\phantom{\ket{0010},} &\phantom{\ket{0100},} &\ket{0110}, \\
        \ket{0001}, &\ket{0011},           &\ket{0101},           &\ket{0111}, \\
        \ket{1000}, &\ket{1010},           &\ket{1100},           &\ket{1110}, \\
        \ket{1001}, &\phantom{\ket{1011},} &\phantom{\ket{1101},} &\ket{1111}\phantom{,}
    \end{Bmatrix}
\end{equation}
with the basis states of the kernel taken in the given order. Under the relation of $4$-compatibility, the compatibility matrix associated with this set is given by
\begingroup
\setcounter{MaxMatrixCols}{12}
\begin{equation}
    C 
    = \begin{pmatrix}
       1 & 0 & 0 & 0 & 0 & 0 & 1 & 0 & 0 & 0  & 0  & 0  \\
       0 & 0 & 0 & 1 & 0 & 0 & 0 & 0 & 0 & 0  & 0  & 0  \\
       1 & 0 & 0 & 0 & 0 & 0 & 1 & 0 & 0 & 0  & 0  & 0  \\
       0 & 0 & 1 & 0 & 0 & 0 & 0 & 0 & 0 & 0  & 1  & 0  \\
       0 & 0 & 0 & 0 & 0 & 0 & 0 & 1 & 0 & 0  & 0  & 0  \\
       0 & 0 & 0 & 1 & 0 & 0 & 0 & 0 & 0 & 0  & 0  & 0  \\
       0 & 0 & 0 & 0 & 0 & 0 & 0 & 0 & 1 & 0  & 0  & 0  \\
       0 & 0 & 0 & 0 & 1 & 0 & 0 & 0 & 0 & 0  & 0  & 0  \\
       0 & 1 & 0 & 0 & 0 & 0 & 0 & 0 & 0 & 1  & 0  & 0  \\
       0 & 0 & 0 & 0 & 0 & 1 & 0 & 0 & 0 & 0  & 0  & 1  \\
       0 & 0 & 0 & 0 & 0 & 0 & 0 & 0 & 1 & 0  & 0  & 0  \\
       0 & 0 & 0 & 0 & 0 & 1 & 0 & 0 & 0 & 0  & 0  & 1  \\
    \end{pmatrix}.
\end{equation}
\endgroup
The eigenvalue with greatest absolute value of this matrix is $\abs{\lambda_{\max}} \approx 1.618$, the golden ratio, matching the result obtained in Ref \cite{Yang-Liu-Gorshkov-Iadecola2020}. Noting that all states in $\cll{S}$ are local chain eigenstates of $V$, \cref{theorem:general-l-chain-fragmentation} asserts that this model is fragmented.

\subsection{Discussion}
\label{subsec:l-site:discussion}

The discussion in \cref{sec:discussion}, suitably adapted, also applies to this more general case. Let $l_{\max}$ be the maximum number of sites in which the local terms that make up a given chain Hamiltonian act. The bound given in \cref{theorem:maximal-dimension-entangled} and the results of \cref{theorem:maximal-dimension-excess} still hold for $L = l_{\max}$. Similarly, we can now consider the action of the cyclic group of order $l_{\max}$ to study the compatibility relations among states.

The argument that with more product eigenstates the likelihood of fragmentation increases still holds, even with the different notions of compatibility. Now, however, the structure of the compatibility relation becomes more complicated. For example, under $3$-compatibility, no set containing only two or three product states can be exponential, see \cref{app:smallest-three-exponential}. In contrast, as shown by \cref{eq:three-state-exponential}, under $2$-compatibility, there exists exponential sets with only three states.

The cyclic action can be suitably generalized to models with local terms acting on a greater number of sites, we need only consider the analogous action of a higher order cyclic group:
\begin{definition}
    \label{def:l-cyclic-action}
    Let $\hilb{h}$ be a $d$-dimensional and let $\group{C}_{l} \coloneqq \langle g \mid g^{l} = e \rangle$ be the $l$-element cyclic group. The action $\cdot: \group{C}_{l} \cartprod \hilb{h}^{\otimes l} \to \hilb{h}^{\otimes l}$ of $\group{C}_{l}$ on $\hilb{h}^{\otimes l}$, given by
    \[
        g \cdot \ket{\psi_{0}\psi_{1}\dotsc\psi_{l - 1}}
        = \ket{\psi_{1}\dotsc\psi_{l - 1}\psi_{0}}
    \]
    shall be called the cyclic action on $\hilb{h}^{\otimes l}$.  
\end{definition}

Whenever we have a local term acting on $l$-sites which is invariant under the cyclic action of $\group{C}_{l}$, its eigenstates will come in sets related by the cyclic action. That is, any $\group{C}_{l}$-orbit containing an eigenstate will be entirely composed of eigenstates. This provides us with sets of compatible states. More precisely, we have:
\begin{proposition}
    \label{prop:l-orbits-compatible}
    Let $\hilb{h}$ be a $d$-dimensional. For every $l \in \set{N}$, $l \ge 2$, if $\ket{\psi} \in \hilb{h}^{\otimes l}$ is a product state and $\cdot$ the cyclic action on $\hilb{h}^{\otimes l}$ then:
    \[
        \ket{\psi}
        \prec^{l} g \cdot \ket{\psi}
        \prec^{l} \dotsb 
        \prec^{l} g^{l - 1} \cdot \ket{\psi}
        \prec^{l} \ket{\psi}.
    \]
\end{proposition}
\begin{proof}
    Fix some $l \ge 2$. Observe that, by definition of the cyclic action and $l$-compatibility, we have $\ket{\psi} \prec^{l} g \cdot \ket{\psi}$ for any product state $\ket{\psi} \in \hilb{h}$. It follows that for all $n \in \set{N}$, $g^{n} \cdot \ket{\psi} \prec^{l} g^{n + 1} \cdot \ket{\psi}$. Since $g^{l} = e$, by definition of the cyclic group, the chain ends at $g^{l - 1} \cdot \ket{\psi} \prec^{l} \ket{\psi}$. 
\end{proof}

As in the case in \cref{sec:discussion}, the $\group{C}_{l}$-orbits of eigenstates of a given $l$-local term are made up of compatible states but they need not be mutually orthogonal. In this way, the requirement of large eigenspaces and invariance under the cyclic action remain complementary. Finally, we also note that it may not necessary to require invariance under the cyclic action of all local terms. Simply looking at the presence of orbits in a candidate set of states may be enough.

\section{Summary and outlook}
\label{sec:summary-outlook}

In this work we studied a common feature of some systems exhibiting Hilbert space fragmentation. For a given chain size, the frozen states of these models are not only eigenstates of the chain Hamiltonian, but also eigenstates of each of the local terms composing it. In particular, it is shown that these frozen states are, in some manner, constructed from the few site eigenstates of the original local terms used to construct the Hamiltonian. To make this observation precise, we established, in Sec \ref{sec:basic-definitions}, a formal definition of Hilbert space fragmentation and its related concepts which we believe capture a sufficient part of the phenomenon, enough for our aims. 

Next, in Sec \ref{sec:two-site-interaction-chain}, we presented the notions of compatibility and extendability of product states and its description by means of compatibility matrices. These concepts provide a way of talking about the construction of new states for a given number of sites using a given set of states and the compatibility matrix provides a way of knowing exactly how many such states can be constructed. About the compatibility matrix, we note that similar approaches to compute the number of frozen states are used in Refs \cite{Khemani-Hermele-Nandkishore2020, Yang-Liu-Gorshkov-Iadecola2020}. In those, the computation is made simpler by leveraging the fact that all states are computational states such that one need only consider which single site state can be added to a given state so that it remains frozen. For these cases, the compatibility matrix approach presented here introduces extraneous information. However it provides another way of seeing the process of constructing frozen states and it relies only on a given set of states from which they are to be constructed. Such a set need not be composed only of computational states.

Finally, some properties of these constructed states are established, based on those of the set from which they are constructed and some theorems establishing the fragmentation of certain systems are proved. The remainder of Sec \ref{sec:two-site-interaction-chain} is dedicated to the description of some known fragmented models and to show that the established results and tools are adequate in describing their fragmentation.

In \cref{sec:discussion}, we discussed some aspects of chain models that may contribute  to their fragmentation. First, the existence of a large eigenspace for the local terms. Because the dimension of any maximally entangled subspace of a given tensor Hilbert space is bounded above, any large enough subspace is bound to have at least one product state. If the local terms of the model posses large enough eigenspaces, then we can guarantee some number of product eigenstates which, in turn, makes it more likely to be fragmented. Secondly, the compatibility relation may be characterized in terms of the action of the cyclic group of a given order. If the model happens to be equivariant under this action, or at least its \enquote{main local terms}, the likelihood of it being fragmented also rises. In essence, both these conditions increase the likelihood of a given model satisfying the conditions required by the fragmentation theorems. 

Finally, \cref{sec:chain-general-interaction} generalizes the previous discussions to models which are made up of local terms that act on any finite number of contiguous sites and models with constructed from different local terms acting on different number of sites. A general fragmentation theorem is proved and two models constructed from local terms acting on at least three sites are analysed. The general theorem does not present anything new per se but the greater the number of sites a local term act or the number of local terms, more complicated the structure of the compatibility matrix and harder are the requirements on the set of states which would be used to guarantee fragmentation. The same discussion about the maximal dimension of completely entangle subspace and the action of a cyclic group of appropriate order also hold in the general case. 

Moving forward, it would be interesting to investigate if the discussion of this paper can be extended to higher dimensional models such as the higher dimensional versions of the dipole-conserving model \cite{Khemani-Hermele-Nandkishore2020}, the quad-flip model \cite{Stahl-Nandkishore-Hart2024}, a higher dimensional analogue of the pair-flip model and related group-valued loop models \cite{Balasubramanian-Gopalakrishnan-Sarang-Khudorozhkov-Lake2024, Khudorozhkov-Stahl-Hart-Nandkishore2025, Stahl-Nandkishore-Hart2024, Stephen-Hart-Nandkishore2024} and also models defined on \enquote{intermediate} lattices such as the one treated in Ref \cite{Hahn-McClarty-Luitz2021} which is defined on a ladder. While the given definition of fragmentation and required notions generalize straightforwardly for regular lattices, the task of iteratively extend compatible states to produce frozen states may present new challenges. For example, in a square lattice, there are more possibilities as to how two or more states may \enquote{fit} together so as to be jointly extended. Based on the discussion on Ref \cite{Khemani-Hermele-Nandkishore2020} about two-dimensional versions of the dipole-conseving model, it seems reasonable to expect that the appropriate notion of compatibility in higher dimensions should depend on the particulars of the interactions and conserved quantities present in a given model.  

Furthermore, we remark that throughout this paper we have worked only with product states. Of all the exposed models only the Temperley-Lieb family of models naturally presents us with entangled states among the frozen configurations. Can the approach used here be extended to include such states? Additionally, the given definition of fragmentation states that fragmentation is relative to a given set of states from which the Krylov subspaces are obtained. It is, in principle, possible for a system to be fragmented relative to a set that contains only entangled states. To this point, also, we remark on the appropriateness of the given definition of fragmentation. To what degree does it captures what we would understand as a fragmented system? We think these questions merit further work.

\bibliography{refs}

@article{Moudgalya-Motrunich2022,
    title = {Hilbert Space Fragmentation and Commutant Algebras},
    author = {Moudgalya, Sanjay and Motrunich, Olexei I.},
    journal = {Phys. Rev. X},
    volume = {12},
    issue = {1},
    pages = {011050},
    numpages = {44},
    year = {2022},
    month = {Mar},
    publisher = {American Physical Society},
    doi = {10.1103/PhysRevX.12.011050},
    url = {https://link.aps.org/doi/10.1103/PhysRevX.12.011050}
}

@article{Parthasarathy2004,
    title={On the maximal dimension of a completely entangled subspace for finite level quantum systems},
    author={Parthasarathy, Kalyanapuram Rangachari},
    journal={Proceedings Mathematical Sciences},
    volume={114},
    number={4},
    pages={365--374},
    year={2004},
    publisher={Springer}
}

@misc{Caha-Nagaj18,
    title={The pair-flip model: a very entangled translationally invariant spin chain}, 
    author={Libor Caha and Daniel Nagaj},
    year={2018},
    eprint={1805.07168},
    archivePrefix={arXiv},
    primaryClass={quant-ph},
    url={https://arxiv.org/abs/1805.07168}, 
}

@article{Rakovzsky-Sala-Verresen-Knap-Pollman20,
    title = {Statistical localization: From strong fragmentation to strong edge modes},
    author = {Rakovszky, Tibor and Sala, Pablo and Verresen, Ruben and Knap, Michael and Pollmann, Frank},
    journal = {Phys. Rev. B},
    volume = {101},
    issue = {12},
    pages = {125126},
    numpages = {23},
    year = {2020},
    month = {Mar},
    publisher = {American Physical Society},
    doi = {10.1103/PhysRevB.101.125126},
    url = {https://link.aps.org/doi/10.1103/PhysRevB.101.125126}
}

@article{Sala-Rakovszky-Verresen-Knap-Pollmann2020,
    title = {Ergodicity Breaking Arising from Hilbert Space Fragmentation in Dipole-Conserving Hamiltonians},
    author = {Sala, Pablo and Rakovszky, Tibor and Verresen, Ruben and Knap, Michael and Pollmann, Frank},
    journal = {Phys. Rev. X},
    volume = {10},
    issue = {1},
    pages = {011047},
    numpages = {19},
    year = {2020},
    month = {Feb},
    publisher = {American Physical Society},
    doi = {10.1103/PhysRevX.10.011047},
    url = {https://link.aps.org/doi/10.1103/PhysRevX.10.011047}
}

@article{Khemani-Hermele-Nandkishore2020,
    title = {Localization from Hilbert space shattering: From theory to physical realizations},
    author = {Khemani, Vedika and Hermele, Michael and Nandkishore, Rahul},
    journal = {Phys. Rev. B},
    volume = {101},
    issue = {17},
    pages = {174204},
    numpages = {17},
    year = {2020},
    month = {May},
    publisher = {American Physical Society},
    doi = {10.1103/PhysRevB.101.174204},
    url = {https://link.aps.org/doi/10.1103/PhysRevB.101.174204}
}

@article{Werner1990,
    author = {Werner, Reinhard F.},
    title = {Remarks on a quantum state extension problem},
    journal = {Letters in Mathematical Physics},
    year = {1990},
    month = {may},
    volume = {19},
    number = {4},
    pages = {319-326},
    doi = {10.1007/BF00429951},
    adsurl = {https://ui.adsabs.harvard.edu/abs/1990LMaPh..19..319W}
}

@article{Kaufman-Tai-Lukin-Rispoli-Schittko-Preiss-Greiner2016,
	title = {Quantum thermalization through entanglement in an isolated many-body system},
	volume = {353},
	issn = {0036-8075, 1095-9203},
	url = {https://www.science.org/doi/10.1126/science.aaf6725},
	doi = {10.1126/science.aaf6725},
	pages = {794--800},
	number = {6301},
	journal = {Science},
	author = {Kaufman, Adam M. and Tai, M. Eric and Lukin, Alexander and Rispoli, Matthew and Schittko, Robert and Preiss, Philipp M. and Greiner, Markus},
	year = {2016},
    month = {Aug},
}

@article{Gring-Kuhnert-Langen-Kitagawa-Rauer-Schreitl-Mazets-Smith-Demler-Schmiedmayer2012,
	title = {Relaxation and Prethermalization in an Isolated Quantum System},
	volume = {337},
	issn = {0036-8075, 1095-9203},
	url = {https://www.science.org/doi/10.1126/science.1224953},
	doi = {10.1126/science.1224953},
	pages = {1318--1322},
	number = {6100},
	journal = {Science},
	author = {Gring, M. and Kuhnert, M. and Langen, T. and Kitagawa, T. and Rauer, B. and Schreitl, M. and Mazets, I. and Smith, D. Adu and Demler, E. and Schmiedmayer, J.},
	year = {2012},
    month = {09},
	langid = {english},
}

@article{Gogolin-Eisert2016,
	title = {Equilibration, thermalisation, and the emergence of statistical mechanics in closed quantum systems},
	volume = {79},
	issn = {0034-4885, 1361-6633},
	url = {https://iopscience.iop.org/article/10.1088/0034-4885/79/5/056001},
	doi = {10.1088/0034-4885/79/5/056001},
	pages = {056001},
	number = {5},
	journal = {Reports on Progress in Physics},
	author = {Gogolin, Christian and Eisert, Jens},
	year = {2016},
    month = {05},
}

@article{Polkovnikov-Sengupta-Silva-Vengalattore2011,
	title = {\textit{Colloquium} : Nonequilibrium dynamics of closed interacting quantum systems},
	volume = {83},
	rights = {http://link.aps.org/licenses/aps-default-license},
	issn = {0034-6861, 1539-0756},
	url = {https://link.aps.org/doi/10.1103/RevModPhys.83.863},
	doi = {10.1103/RevModPhys.83.863},
	shorttitle = {\textit{Colloquium}},
	pages = {863--883},
	number = {3},
	journal = {Reviews of Modern Physics},
	author = {Polkovnikov, Anatoli and Sengupta, Krishnendu and Silva, Alessandro and Vengalattore, Mukund},
	year = {2011},
    month = {08},
	langid = {english},
}

@article{Essler-Fagotti2016,
	title = {Quench dynamics and relaxation in isolated integrable quantum spin chains},
	volume = {2016},
	issn = {1742-5468},
	url = {https://iopscience.iop.org/article/10.1088/1742-5468/2016/06/064002},
	doi = {10.1088/1742-5468/2016/06/064002},
	pages = {064002},
	number = {6},
	journal = {Journal of Statistical Mechanics: Theory and Experiment},
	author = {Essler, Fabian H L and Fagotti, Maurizio},
	year = {2016},
    month = {06},
}

@article{Abanin-Altman-Bloch-Serbyn2019,
	title = {\textit{Colloquium} : Many-body localization, thermalization, and entanglement},
	volume = {91},
	issn = {0034-6861, 1539-0756},
	url = {https://link.aps.org/doi/10.1103/RevModPhys.91.021001},
	doi = {10.1103/RevModPhys.91.021001},
	shorttitle = {\textit{Colloquium}},
	pages = {021001},
	number = {2},
	journal = {Reviews of Modern Physics},
	author = {Abanin, Dmitry A. and Altman, Ehud and Bloch, Immanuel and Serbyn, Maksym},
	year = {2019},
    month = {05},
	langid = {english},
}

@article{Nandkishore-Huse2015,
	title = {Many-Body Localization and Thermalization in Quantum Statistical Mechanics},
	volume = {6},
	issn = {1947-5454, 1947-5462},
	url = {https://www.annualreviews.org/doi/10.1146/annurev-conmatphys-031214-014726},
	doi = {10.1146/annurev-conmatphys-031214-014726},
	pages = {15--38},
	number = {1},
	journal = {Annual Review of Condensed Matter Physics},
	author = {Nandkishore, Rahul and Huse, David A.},
	year = {2015},
    month = {03},
	langid = {english},
}

@article{DAlessio-Kafri-Polkovnikov-Rigol2016,
	title = {From quantum chaos and eigenstate thermalization to statistical mechanics and thermodynamics},
	volume = {65},
	issn = {0001-8732, 1460-6976},
	url = {http://www.tandfonline.com/doi/full/10.1080/00018732.2016.1198134},
	doi = {10.1080/00018732.2016.1198134},
	pages = {239--362},
	number = {3},
	journal = {Advances in Physics},
	author = {D'Alessio, Luca and Kafri, Yariv and Polkovnikov, Anatoli and Rigol, Marcos},
	year = {2016},
    month = {05},
	langid = {english},
}

@article{Mori-Ikeda-Kaminishi-Ueda2018,
	title = {Thermalization and prethermalization in isolated quantum systems: a theoretical overview},
	volume = {51},
	issn = {0953-4075, 1361-6455},
	url = {https://iopscience.iop.org/article/10.1088/1361-6455/aabcdf},
	doi = {10.1088/1361-6455/aabcdf},
	shorttitle = {Thermalization and prethermalization in isolated quantum systems},
	pages = {112001},
	number = {11},
	journal = {Journal of Physics B: Atomic, Molecular and Optical Physics},
	author = {Mori, Takashi and Ikeda, Tatsuhiko N and Kaminishi, Eriko and Ueda, Masahito},
	year = {2018},
    month = {06},
}

@article{Turner-Michailidis-Abanin-Serbyn-Papic2018,
	title = {Weak ergodicity breaking from quantum many-body scars},
	volume = {14},
	issn = {1745-2473, 1745-2481},
	url = {https://www.nature.com/articles/s41567-018-0137-5},
	doi = {10.1038/s41567-018-0137-5},
	pages = {745--749},
	number = {7},
	journal = {Nature Physics},
	author = {Turner, C. J. and Michailidis, A. A. and Abanin, D. A. and Serbyn, M. and Papić, Z.},
	year = {2018},
    month = {Jul},
	langid = {english},
}

@article{Chandran-Iadecola-Khemani-Moessner2023,
	title = {Quantum Many-Body Scars: A Quasiparticle Perspective},
	volume = {14},
	rights = {http://creativecommons.org/licenses/by/4.0/},
	issn = {1947-5454, 1947-5462},
	url = {https://www.annualreviews.org/doi/10.1146/annurev-conmatphys-031620-101617},
	doi = {10.1146/annurev-conmatphys-031620-101617},
	shorttitle = {Quantum Many-Body Scars},
	pages = {443--469},
	number = {1},
	journal = {Annual Review of Condensed Matter Physics},
	author = {Chandran, Anushya and Iadecola, Thomas and Khemani, Vedika and Moessner, Roderich},
	year = {2023},
    month = {03},
	langid = {english},
}

@article{Moudgalya-Bernevig-Regnault2022,
	title = {Quantum many-body scars and Hilbert space fragmentation: a review of exact results},
	volume = {85},
	issn = {0034-4885, 1361-6633},
	url = {https://iopscience.iop.org/article/10.1088/1361-6633/ac73a0},
	doi = {10.1088/1361-6633/ac73a0},
	shorttitle = {Quantum many-body scars and Hilbert space fragmentation},
	pages = {086501},
	number = {8},
	journal = {Reports on Progress in Physics},
	author = {Moudgalya, Sanjay and Bernevig, B Andrei and Regnault, Nicolas},
	year = {2022},
    month = {08},
}

@article{Rigol-Dunjko-Olshanii2008,
	title = {Thermalization and its mechanism for generic isolated quantum systems},
	volume = {452},
	rights = {http://www.springer.com/tdm},
	issn = {0028-0836, 1476-4687},
	url = {https://www.nature.com/articles/nature06838},
	doi = {10.1038/nature06838},
	pages = {854--858},
	number = {7189},
	journal = {Nature},
	author = {Rigol, Marcos and Dunjko, Vanja and Olshanii, Maxim},
	year = {2008},
    month = {04},
	langid = {english},
}

@article{Santos-Rigol2010,
	title = {Onset of quantum chaos in one-dimensional bosonic and fermionic systems and its relation to thermalization},
	volume = {81},
	rights = {http://link.aps.org/licenses/aps-default-license},
	issn = {1539-3755, 1550-2376},
	url = {https://link.aps.org/doi/10.1103/PhysRevE.81.036206},
	doi = {10.1103/PhysRevE.81.036206},
	pages = {036206},
	number = {3},
	journal = {Physical Review E},
	author = {Santos, Lea F. and Rigol, Marcos},
	year = {2010},
    month = {03},
	langid = {english},
}

@article{Srednicki1994,
    title = {Chaos and quantum thermalization},
    author = {Srednicki, Mark},
    journal = {Phys. Rev. E},
    volume = {50},
    issue = {2},
    pages = {888--901},
    numpages = {0},
    year = {1994},
    month = {Aug},
    publisher = {American Physical Society},
    doi = {10.1103/PhysRevE.50.888},
    url = {https://link.aps.org/doi/10.1103/PhysRevE.50.888}
}

@article{Deutsch1991,
    title = {Quantum statistical mechanics in a closed system},
    author = {Deutsch, J. M.},
    journal = {Phys. Rev. A},
    volume = {43},
    issue = {4},
    pages = {2046--2049},
    numpages = {0},
    year = {1991},
    month = {Feb},
    publisher = {American Physical Society},
    doi = {10.1103/PhysRevA.43.2046},
    url = {https://link.aps.org/doi/10.1103/PhysRevA.43.2046}
}

@article{Deutsch2018,
    title={Eigenstate thermalization hypothesis},
    volume={81},
    ISSN={1361-6633},
    url={http://dx.doi.org/10.1088/1361-6633/aac9f1},
    DOI={10.1088/1361-6633/aac9f1},
    number={8},
    journal={Reports on Progress in Physics},
    publisher={IOP Publishing},
    author={Deutsch, Joshua M},
    year={2018},
    month=July,
    pages={082001} 
}

@article{Pai-Pretko-Nadkishore2019,
    title = {Localization in Fractonic Random Circuits},
    author = {Pai, Shriya and Pretko, Michael and Nandkishore, Rahul M.},
    journal = {Phys. Rev. X},
    volume = {9},
    issue = {2},
    pages = {021003},
    numpages = {21},
    year = {2019},
    month = {Apr},
    publisher = {American Physical Society},
    doi = {10.1103/PhysRevX.9.021003},
    url = {https://link.aps.org/doi/10.1103/PhysRevX.9.021003}
}

@article{Balasubramanian-Gopalakrishnan-Sarang-Khudorozhkov-Lake2024,
    title = {Glassy Word Problems: Ultraslow Relaxation, Hilbert Space Jamming, and Computational Complexity},
    author = {Balasubramanian, Shankar and Gopalakrishnan, Sarang and Khudorozhkov, Alexey and Lake, Ethan},
    journal = {Phys. Rev. X},
    volume = {14},
    issue = {2},
    pages = {021034},
    numpages = {47},
    year = {2024},
    month = {May},
    publisher = {American Physical Society},
    doi = {10.1103/PhysRevX.14.021034},
    url = {https://link.aps.org/doi/10.1103/PhysRevX.14.021034}
}

@book{Horn-Johnson2013,
    title = {Matrix Analysis},
    author = {Roger A. Horn and Charles R. Johnson},
    publisher = {Cambridge University Press},
    isbn = {978-0-521-54823-6},
    year = {2013},
    series = {},
    number = {},
    edition = {2nd ed.},
    volume = {},
}

@inbook{Moudgalya-Prem-Nandkishore-Regnault-Bernevig2021,
    title={Thermalization and Its Absence within Krylov Subspaces of a Constrained Hamiltonian},
    ISBN={9789811231711},
    url={http://dx.doi.org/10.1142/9789811231711_0009},
    DOI={10.1142/9789811231711_0009},
    booktitle={Memorial Volume for Shoucheng Zhang},
    publisher={WORLD SCIENTIFIC},
    author={Moudgalya, Sanjay and Prem, Abhinav and Nandkishore, Rahul and Regnault, Nicolas and Bernevig, B. Andrei},
    year={2021},
    month={Sept},
    pages={147–209},
}

@article{Stahl-Nandkishore-Hart2024,
	title = {Topologically stable ergodicity breaking from emergent higher-form symmetries in generalized quantum loop models},
	pages = {068},
	author = {Stahl, Charles and Nandkishore, Rahul and Hart, Oliver},
	journal = {SciPost Phys.},
	volume = {16},
	year = {2024},
	publisher = {SciPost},
	doi = {10.21468/SciPostPhys.16.3.068},
	url = {https://scipost.org/10.21468/SciPostPhys.16.3.068}
}

@article{Stephen-Hart-Nandkishore2024,
    title = {Ergodicity Breaking Provably Robust to Arbitrary Perturbations},
    author = {Stephen, David T. and Hart, Oliver and Nandkishore, Rahul M.},
    journal = {Phys. Rev. Lett.},
    volume = {132},
    issue = {4},
    pages = {040401},
    numpages = {6},
    year = {2024},
    month = {Jan},
    publisher = {American Physical Society},
    doi = {10.1103/PhysRevLett.132.040401},
    url = {https://link.aps.org/doi/10.1103/PhysRevLett.132.040401}
}

@article{Read-Saleur2007,
    title = {Enlarged symmetry algebras of spin chains, loop models, and S-matrices},
    author = {N. Read and H. Saleur},
    journal = {Nuclear Physics B},
    volume = {777},
    number = {3},
    pages = {263-315},
    year = {2007},
    issn = {0550-3213},
    doi = {https://doi.org/10.1016/j.nuclphysb.2007.03.007},
    url = {https://www.sciencedirect.com/science/article/pii/S0550321307001745},
}

@article{Barber-Batchelor1989,
    title = {Spectrum of the biquadratic spin-1 antiferromagnetic chain},
    author = {Barber, Michael N. and Batchelor, Murray T.},
    journal = {Phys. Rev. B},
    volume = {40},
    issue = {7},
    pages = {4621--4626},
    numpages = {0},
    year = {1989},
    month = {Sep},
    publisher = {American Physical Society},
    doi = {10.1103/PhysRevB.40.4621},
    url = {https://link.aps.org/doi/10.1103/PhysRevB.40.4621}
}

@article{Batchelor-Barber1990,
    author = {M T Batchelor and M N Barber},
    title = {Spin-s quantum chains and Temperley-Lieb algebras},
    journal = {Journal of Physics A: Mathematical and General},
    doi = {10.1088/0305-4470/23/1/004},
    url = {https://doi.org/10.1088/0305-4470/23/1/004},
    year = {1990},
    month = {jan},
    publisher = {},
    volume = {23},
    number = {1},
    pages = {L15},
}

@article{Aufgebauer-Klümper2010,
    author = {Aufgebauer, Britta and Klümper, Andreas},
    title = {Quantum spin chains of Temperley–Lieb type: periodic boundary conditions, spectral
    multiplicities and finite temperature},
    journal = {Journal of Statistical Mechanics: Theory and Experiment},
    doi = {10.1088/1742-5468/2010/05/P05018},
    url = {https://doi.org/10.1088/1742-5468/2010/05/P05018},
    year = {2010},
    month = {may},
    publisher = {},
    volume = {2010},
    number = {05},
    pages = {P05018},
}

@article{Yang-Liu-Gorshkov-Iadecola2020,
    title = {Hilbert-Space Fragmentation from Strict Confinement},
    author = {Yang, Zhi-Cheng and Liu, Fangli and Gorshkov, Alexey V. and Iadecola, Thomas},
    journal = {Phys. Rev. Lett.},
    volume = {124},
    issue = {20},
    pages = {207602},
    numpages = {6},
    year = {2020},
    month = {May},
    publisher = {American Physical Society},
    doi = {10.1103/PhysRevLett.124.207602},
    url = {https://link.aps.org/doi/10.1103/PhysRevLett.124.207602}
}

@article{Khudorozhkov-Stahl-Hart-Nandkishore2025,
    title = {Robust Hilbert space fragmentation in group-valued loop models},
    author = {Khudorozhkov, Alexey and Stahl, Charles and Hart, Oliver and Nandkishore, Rahul},
    journal = {Phys. Rev. B},
    volume = {111},
    issue = {2},
    pages = {024310},
    numpages = {25},
    year = {2025},
    month = {Jan},
    publisher = {American Physical Society},
    doi = {10.1103/PhysRevB.111.024310},
    url = {https://link.aps.org/doi/10.1103/PhysRevB.111.024310}
}

@article{Hahn-McClarty-Luitz2021,
	title = {Information dynamics in a model with Hilbert space fragmentation},
	pages = {074},
	author = {Hahn, Dominik and McClarty, Paul A. and Luitz, David J.},
	journal = {SciPost Phys.},
	volume = {11},
	year = {2021},
	publisher = {SciPost},
	doi = {10.21468/SciPostPhys.11.4.074},
	url = {https://scipost.org/10.21468/SciPostPhys.11.4.074}
}

@article{Han-Chen-Lake2026,
	title = {Exponentially slow thermalization and the robustness of Hilbert space fragmentation},
	volume = {113},
	issn = {2469-9950, 2469-9969},
	url = {https://link.aps.org/doi/10.1103/zyfw-1rsd},
	doi = {10.1103/zyfw-1rsd},
	pages = {L180301},
	number = {18},
	journal = {Physical Review B},
	author = {Han, Yiqiu and Chen, Xiao and Lake, Ethan},
	year = {2026},
    month = {05},
	langid = {english},
}

@article{Stahl-Hart-Khudorozhkov-Nandkishore2025,
	title = {Strong Hilbert space fragmentation and fractons from subsystem and higher-form symmetries},
	volume = {112},
	issn = {2469-9950, 2469-9969},
	url = {https://link.aps.org/doi/10.1103/gp2w-mlkk},
	doi = {10.1103/gp2w-mlkk},
	pages = {104316},
	number = {10},
	journal = {Physical Review B},
	author = {Stahl, Charles and Hart, Oliver and Khudorozhkov, Alexey and Nandkishore, Rahul},
	year = {2025},
    month = {09},
	langid = {english},
}

@article{Aditya2025,
	title = {Diagnostics of Hilbert space fragmentation, freezing transition, and its effects in the family of quantum East models involving varying range of constraints},
	volume = {112},
	issn = {2469-9950, 2469-9969},
	url = {https://link.aps.org/doi/10.1103/7j6x-74f1},
	doi = {10.1103/7j6x-74f1},
	pages = {195413},
	number = {19},
	journal = {Physical Review B},
	author = {Aditya, Sreemayee},
	year = {2025},
    month = {11},
	langid = {english},
}

@article{Aditya-Dhar-Sen2024,
	title = {Subspace-restricted thermalization in a correlated-hopping model with strong Hilbert space fragmentation characterized by irreducible strings},
	volume = {110},
	issn = {2469-9950, 2469-9969},
	url = {https://link.aps.org/doi/10.1103/PhysRevB.110.045418},
	doi = {10.1103/PhysRevB.110.045418},
	pages = {045418},
	number = {4},
	journal = {Physical Review B},
	author = {Aditya, Sreemayee and Dhar, Deepak and Sen, Diptiman},
	year = {2024},
    month = {07},
	langid = {english},
}

@article{Chattopadhyay-Mukherjee-Sengupta-Sen2023,
	title = {Strong Hilbert space fragmentation via emergent quantum drums in two dimensions},
	volume = {14},
	issn = {2542-4653},
	url = {https://scipost.org/10.21468/SciPostPhys.14.6.146},
	doi = {10.21468/SciPostPhys.14.6.146},
	pages = {146},
	number = {6},
	journal = {{SciPost} Physics},
	author = {Chattopadhyay, Anwesha and Mukherjee, Bhaskar and Sengupta, Krishnendu and Sen, Arnab},
	year = {2023},
    month = {06},
	langid = {english},
}

@article{Zadnik-Fagotti2021,
	title = {The Folded Spin-1/2 {XXZ} Model: I. Diagonalisation, Jamming, and Ground State Properties},
	volume = {4},
	issn = {2666-9366},
	url = {https://scipost.org/10.21468/SciPostPhysCore.4.2.010},
	doi = {10.21468/SciPostPhysCore.4.2.010},
	shorttitle = {The Folded Spin-1/2 {XXZ} Model},
	pages = {010},
	number = {2},
	journal = {{SciPost} Physics Core},
	author = {Zadnik, Lenart and Fagotti, Maurizio},
	year = {2021},
    month = {04},
	langid = {english},
}

@article{Ritort-Sollich2003,
    author = {F. Ritort and P. Sollich},
    title = {Glassy dynamics of kinetically constrained models},
    journal = {Advances in Physics},
    volume = {52},
    number = {4},
    pages = {219--342},
    year = {2003},
    publisher = {Taylor \& Francis},
    doi = {10.1080/0001873031000093582},
    URL = {https://doi.org/10.1080/0001873031000093582},
    eprint = {https://doi.org/10.1080/0001873031000093582}
}

@article{Bergholtz-Karlhede2005,
    title = {Half-Filled Lowest Landau Level on a Thin Torus},
    author = {Bergholtz, Emil J. and Karlhede, Anders},
    journal = {Phys. Rev. Lett.},
    volume = {94},
    issue = {2},
    pages = {026802},
    numpages = {4},
    year = {2005},
    month = {Jan},
    publisher = {American Physical Society},
    doi = {10.1103/PhysRevLett.94.026802},
    url = {https://link.aps.org/doi/10.1103/PhysRevLett.94.026802}
}

@article{Bergholtz-Karlhede2006,
    doi = {10.1088/1742-5468/2006/04/L04001},
    url = {https://doi.org/10.1088/1742-5468/2006/04/L04001},
    year = {2006},
    month = {apr},
    publisher = {},
    volume = {2006},
    number = {04},
    pages = {L04001},
    author = {Bergholtz, Emil J and Karlhede, Anders},
    title = {‘One-dimensional’ theory of the quantum Hall system},
    journal = {Journal of Statistical Mechanics: Theory and Experiment}
}

@article{Olmos-Müller-Lesanovsky2010,
   title={Thermalization of a strongly interacting 1D Rydberg lattice gas},
   volume={12},
   ISSN={1367-2630},
   url={http://dx.doi.org/10.1088/1367-2630/12/1/013024},
   DOI={10.1088/1367-2630/12/1/013024},
   number={1},
   journal={New Journal of Physics},
   publisher={IOP Publishing},
   author={Olmos, B and Müller, M and Lesanovsky, I},
   year={2010},
   month={Jan}, 
   pages={013024},
}

@article{Sikora-Shannon-Pollmann-Penc-Fulde2011,
    title = {Extended quantum $U(1)$-liquid phase in a three-dimensional quantum dimer model},
    author = {Sikora, Olga and Shannon, Nic and Pollmann, Frank and Penc, Karlo and Fulde, Peter},
    journal = {Phys. Rev. B},
    volume = {84},
    issue = {11},
    pages = {115129},
    numpages = {20},
    year = {2011},
    month = {Sep},
    publisher = {American Physical Society},
    doi = {10.1103/PhysRevB.84.115129},
    url = {https://link.aps.org/doi/10.1103/PhysRevB.84.115129}
}

@article{Nakamura-Wang-Bergholtz2012,
    title={Exactly Solvable Fermion Chain Describing a $\ensuremath{\nu}=1/3$ Fractional Quantum Hall State},
    volume={109},
    ISSN={1079-7114},
    url={http://dx.doi.org/10.1103/PhysRevLett.109.016401},
    DOI={10.1103/physrevlett.109.016401},
    number={1},
    journal={Physical Review Letters},
    publisher={American Physical Society (APS)},
    author={Nakamura, Masaaki and Wang, Zheng-Yuan and Bergholtz, Emil J.},
    year={2012},
    month={July},
}

@article{vanHorssen-Levi-Garrahan2015,
    title = {Dynamics of many-body localization in a translation-invariant quantum glass model},
    author = {van Horssen, Merlijn and Levi, Emanuele and Garrahan, Juan P.},
    journal = {Phys. Rev. B},
    volume = {92},
    issue = {10},
    pages = {100305(R)},
    numpages = {5},
    year = {2015},
    month = {Sep},
    publisher = {American Physical Society},
    doi = {10.1103/PhysRevB.92.100305},
    url = {https://link.aps.org/doi/10.1103/PhysRevB.92.100305}
}

@article{Lan-vanHorssen-Powell-Garrahan2018,
    title={Quantum Slow Relaxation and Metastability due to Dynamical Constraints},
    volume={121},
    ISSN={1079-7114},
    url={http://dx.doi.org/10.1103/PhysRevLett.121.040603},
    DOI={10.1103/physrevlett.121.040603},
    number={4},
    journal={Physical Review Letters},
    publisher={American Physical Society (APS)},
    author={Lan, Zhihao and van Horssen, Merlijn and Powell, Stephen and Garrahan, Juan P.},
    year={2018},
    month={July},
}

@misc{Gopalakrishnan-Bahti2018,
    title={Facilitated quantum cellular automata as simple models with nonthermal eigenstates and dynamics}, 
    author={Sarang Gopalakrishnan and Bahti Zakirov},
    year={2018},
    eprint={1802.07729},
    archivePrefix={arXiv},
    primaryClass={cond-mat.stat-mech},
    url={https://arxiv.org/abs/1802.07729}, 
}

\appendix 

\crefalias{section}{appendix}
\section{Compatibility matrix of the dipole-conserving model}
\label{app:compatibility-dipole}

The kernel of the operator $P$, \cref{eq:dipole-main-term}, is spanned by the following nineteen available computational states:
\begin{equation}
    \cll{S}
    \coloneqq \begin{Bmatrix}
        \ket{{-}{-}{-}},           &\ket{{-}{-}\mz},           &\ket{{-}{-}{+}},           \\
        \ket{{-}\mz{-}},           &\ket{{-}\mz\mz},           &\ket{{-}\mz{+}},           \\
        \phantom{\ket{{-}{+}{-}},} &\phantom{\ket{{-}{+}\mz},} &\ket{{-}{+}{+}},           \\
        \ket{\mz{-}{-}},           &\phantom{\ket{\mz{-}\mz},} &\phantom{\ket{\mz{-}{+}},} \\
        \ket{\mz\mz{-}},           &\ket{\mz\mz\mz},           &\ket{\mz\mz{+}},           \\
        \phantom{\ket{\mz{+}{-}},} &\phantom{\ket{\mz{+}\mz},} &\ket{\mz{+}{+}},           \\
        \ket{{+}{-}{-}},           &\phantom{\ket{{+}{-}\mz},} &\phantom{\ket{{+}{-}{+}},} \\
        \ket{{+}\mz{-}},           &\ket{{+}\mz\mz},           &\ket{{+}\mz{+}},           \\
        \ket{{+}{+}{-}},           &\ket{{+}{+}\mz},           &\ket{{+}{+}{+}}\phantom{,}
    \end{Bmatrix}
\end{equation}
Taken in the given order, the associated compatibility matrix under $3$-compatibility, is given by
\begin{widetext}
\setcounter{MaxMatrixCols}{19}
\begin{equation}
    C 
    = \begin{pmatrix}
        1 & 0 & 0 & 0 & 0 & 0 & 0 & 1 & 0 & 0  & 0  & 0  & 1  & 0  & 0  & 0  & 0  & 0  & 0 \\
        1 & 0 & 0 & 0 & 0 & 0 & 0 & 1 & 0 & 0  & 0  & 0  & 1  & 0  & 0  & 0  & 0  & 0  & 0 \\
        1 & 0 & 0 & 0 & 0 & 0 & 0 & 1 & 0 & 0  & 0  & 0  & 1  & 0  & 0  & 0  & 0  & 0  & 0 \\
        0 & 1 & 0 & 0 & 0 & 0 & 0 & 0 & 0 & 0  & 0  & 0  & 0  & 0  & 0  & 0  & 0  & 0  & 0 \\
        0 & 1 & 0 & 0 & 0 & 0 & 0 & 0 & 0 & 0  & 0  & 0  & 0  & 0  & 0  & 0  & 0  & 0  & 0 \\
        0 & 1 & 0 & 0 & 0 & 0 & 0 & 0 & 0 & 0  & 0  & 0  & 0  & 0  & 0  & 0  & 0  & 0  & 0 \\
        0 & 0 & 1 & 0 & 0 & 0 & 0 & 0 & 0 & 0  & 0  & 0  & 0  & 0  & 0  & 0  & 0  & 0  & 0 \\
        0 & 0 & 0 & 1 & 0 & 0 & 0 & 0 & 1 & 0  & 0  & 0  & 0  & 1  & 0  & 0  & 0  & 0  & 0 \\
        0 & 0 & 0 & 0 & 1 & 0 & 0 & 0 & 0 & 1  & 0  & 0  & 0  & 0  & 1  & 0  & 0  & 0  & 0 \\
        0 & 0 & 0 & 0 & 1 & 0 & 0 & 0 & 0 & 1  & 0  & 0  & 0  & 0  & 1  & 0  & 0  & 0  & 0 \\
        0 & 0 & 0 & 0 & 1 & 0 & 0 & 0 & 0 & 1  & 0  & 0  & 0  & 0  & 1  & 0  & 0  & 0  & 0 \\
        0 & 0 & 0 & 0 & 0 & 1 & 0 & 0 & 0 & 0  & 1  & 0  & 0  & 0  & 0  & 1  & 0  & 0  & 0 \\
        0 & 0 & 0 & 0 & 0 & 0 & 0 & 0 & 0 & 0  & 0  & 0  & 0  & 0  & 0  & 0  & 1  & 0  & 0 \\
        0 & 0 & 0 & 0 & 0 & 0 & 0 & 0 & 0 & 0  & 0  & 0  & 0  & 0  & 0  & 0  & 0  & 1  & 0 \\
        0 & 0 & 0 & 0 & 0 & 0 & 0 & 0 & 0 & 0  & 0  & 0  & 0  & 0  & 0  & 0  & 0  & 1  & 0 \\
        0 & 0 & 0 & 0 & 0 & 0 & 0 & 0 & 0 & 0  & 0  & 0  & 0  & 0  & 0  & 0  & 0  & 1  & 0 \\
        0 & 0 & 0 & 0 & 0 & 0 & 1 & 0 & 0 & 0  & 0  & 1  & 0  & 0  & 0  & 0  & 0  & 0  & 1 \\
        0 & 0 & 0 & 0 & 0 & 0 & 1 & 0 & 0 & 0  & 0  & 1  & 0  & 0  & 0  & 0  & 0  & 0  & 1 \\
        0 & 0 & 0 & 0 & 0 & 0 & 1 & 0 & 0 & 0  & 0  & 1  & 0  & 0  & 0  & 0  & 0  & 0  & 1
    \end{pmatrix}.
\end{equation}
\end{widetext}
The absolute value of its largest, by absolute value, eigenvalue is approximately $\abs{\lambda_{\max}} \approx 2.2$. This matches the result obtained in Ref \cite{Khemani-Hermele-Nandkishore2020}.

\crefalias{section}{appendix}
\section{Smallest exponential sets under $3$-compatibility}
\label{app:smallest-three-exponential}

We wish to show that the smallest exponential sets of states under the relation of $3$-compatibility all contain four states. This contrasts with the case for $2$-compatibility, under which it is possible to have three state exponential sets. To this end, let $\hilb{h}$ be a $d$-dimensional Hilbert space and $\cll{S} \subset \hilb{h}^{\otimes 3}$ be a set containing three product state. We shall look at all possible relations on $\cll{S}$. There are 512 such relations and some of them are not valid instances of the $3$-compatibility relation when restricted to $\cll{S}$. To discard those which are not valid we first note some conditions that are impossible under $3$-compatibility:

\begin{proposition}
    \label{prop:three-compatibility-impossibility}
    Let $\hilb{h}$ be a $d$-dimensional Hilbert space and let $\ket{\psi}, \ket{\phi}, \ket{\chi} \in \hilb{h}^{\otimes 3}$ be product states. If they are all distinct, then the following configurations are impossible under $3$-compatibility:
    \begin{enumerate}

        \item $\ket{\psi} \prec^{3} \ket{\psi}$, $\ket{\phi} \prec^{3} \ket{\phi}$ and $\ket{\psi} \prec^{3} \ket{\phi}$. 

        \item $\ket{\psi} \prec \ket{\psi}$, $\ket{\psi} \prec^{3} \ket{\phi}$ and $\ket{\phi} \prec^{3} \ket{\chi} \prec^{3} \ket{\phi}$. 

        \item $\ket{\psi} \prec^{3} \ket{\phi} \prec^{3} \ket{\psi}$ and $\ket{\psi} \prec^{3} \ket{\chi} \prec^{3} \ket{\psi}$.
        
        \item $\ket{\psi} \prec^{3} \ket{\psi}, \ket{\phi}, \ket{\chi}$ and $\ket{\phi} \prec^{3} \ket{\chi}$. 

        \item $\ket{\psi} \prec^{3} \ket{\phi} \prec^{3} \ket{\chi} \prec^{3} \ket{\psi}$ and $\ket{\phi} \prec^{3} \ket{\psi}$. 

    \end{enumerate}
\end{proposition}
\begin{proof}
    We establish all the results essentially by showing that each set of conditions, taken together, implies that at least some of the states involved are equal, contradicting the hypothesis.

    \begin{enumerate}

        \item From the definition of $3$-compatibility, $\ket{\psi} \prec^{3} \ket{\psi}$ implies that $\ket{\psi} = \ket{\alpha\alpha\alpha}$ for some $\ket{\alpha} \in \hilb{h}$ and similarly, that $\ket{\phi} = \ket{\beta\beta\beta}$ for some $\ket{\beta} \in \hilb{h}$. If we also have $\ket{\psi} \prec^{3} \ket{\phi}$ then we must have $\ket{\psi} = \ket{\phi}$.

        \item Again, because $\ket{\psi} \prec^{3} \ket{\psi}$, we must have $\ket{\psi} = \ket{\alpha\alpha\alpha}$ for some $\ket{\alpha} \in \hilb{h}$. On the other hand, $\ket{\phi} \prec^{3} \ket{\chi} \prec^{3} \ket{\phi}$ implies that $\ket{\phi} = \ket{\beta\gamma\beta}$ and $\ket{\chi} = \ket{\gamma\beta\gamma}$ for some $\ket{\beta}, \ket{\gamma} \in \hilb{h}$. If we also have $\ket{\psi} \prec^{3} \ket{\phi}$, then we must have $\ket{\beta} = \ket{\gamma} = \ket{\alpha}$. 

        \item By the argument in the previous item, $\ket{\psi} = \ket{\alpha\beta\alpha}$ for some $\ket{\alpha}, \ket{\beta} \in \hilb{h}$ and $\ket{\phi} = \ket{\chi} = \ket{\beta\alpha\beta}$. 

        \item By definition, $\ket{\psi} \prec^{3} \ket{\psi}$ implies that $\ket{\psi} = \ket{\alpha\alpha\alpha}$ for some $\ket{\alpha} \in \hilb{h}$. It follows, also, that $\ket{\phi} = \ket{\alpha\alpha\beta}$ and $\ket{\chi} = \ket{\alpha\alpha\gamma}$ for some $\ket{\beta}, \ket{\gamma} \in \hilb{h}$. If $\ket{\phi} \prec^{3} \ket{\chi}$, then $\ket{\beta} = \ket{\alpha}$ so that $\ket{\phi} = \ket{\psi}$. 
        
        \item The first chain of relations implies that $\ket{\psi} = \ket{\alpha\beta\gamma}$, $\ket{\phi} = \ket{\beta\gamma\alpha}$ and $\ket{\chi} = \ket{\gamma\alpha\beta}$ for some $\ket{\alpha}, \ket{\beta}, \ket{\gamma} \in \hilb{h}$. If we also have $\ket{\phi} \prec^{3} \ket{\psi}$, then we must have $\ket{\beta} = \ket{\alpha} = \ket{\gamma}$. That is, $\ket{\psi} = \ket{\phi} = \ket{\chi}$.

    \end{enumerate}
\end{proof}

The impossibility, under $3$-compatibility, of all these configurations gives us corresponding conditions on the elements of the compatibility matrix that may be simultaneously non zero. It is enough, then, to check the presence of any such impossible configurations in the compatibility matrix of each of the $512$ possible relational configurations on $\cll{S}$ to determine if it is a valid configuration under $3$-compatibility or not. We do not, however, claim that this set of impossible configurations is exhaustive.  

We shall proceed by separating the $512$ possible relations in $\cll{S}$ by the number of elements related by it. That is, by the number of subsets of $\cll{S} \cartprod \cll{S}$ which contains zero, one, two and so on elements. The number of such subsets is given by the corresponding binomial coefficients of $\parens{x  + 1}^{9}$. We have: 

\begin{itemize}
    
    \item First, the empty relation, meaning that the three states are not $3$-compatible with themselves or any other. This does not result in an exponential set.

    \item Next, we have nine cases in which there is only one relation among the three states. All of then correspond to a compatibility matrix with only one non-zero entry and are valid instances of $3$-compatibility. All but the ones with a one in a diagonal entry are nilpotent. The remaining three are idempotent.  

    \item Next, we have thirty six cases in which there are two relations among the three states. Under the conditions implied by \cref{prop:three-compatibility-impossibility}, all of them are valid instances of $3$-compatibility but none represent exponential sets.

    \item Next, we have eighty four cases in which there are three relations among the three states. Twelve of those are invalid under the conditions implied by \cref{prop:three-compatibility-impossibility}. Six of the invalid ones would represent exponential sets. They include the example compatibility matrix of \cref{eq:three-state-exponential} 

    \item Next, we have a hundred and twenty six cases in which there are four relations among the three states. A hundred and two of these configurations are invalid under the conditions implied by \cref{prop:three-compatibility-impossibility}. Forty eight of those would represent be exponential sets. Of the remaing configurations, none represent an exponential set.

    \item Finally, all cases in which there are five or more relations among the three states are invalid under the conditions implied by \cref{prop:three-compatibility-impossibility}. Most of those would represent exponential sets.
\end{itemize}

Finally, we exhibit an example of a four state exponential set under $3$-compatibility. Consider the set $\cll{S} \coloneqq \defset{\ket{\alpha\beta\alpha}, \ket{\beta\alpha\beta}, \ket{\alpha\beta\beta}, \ket{\beta\beta\alpha}}$ for some $\ket{\alpha}, \ket{\beta} \in \hilb{h}$. The compatibility matrix associated to this set is
\begin{equation}
    C
    \coloneqq \begin{pmatrix}
        0 & 1 & 0 & 0 \\
        1 & 0 & 0 & 1 \\
        0 & 1 & 0 & 0 \\
        0 & 0 & 1 & 0
    \end{pmatrix}.
\end{equation}
The absolute value of its greatest, by absolute value, eigenvalue is $\abs{\lambda_{\max}} \approx 1.32$. Combinatorially, the origin of the exponential number of states is that if we have a chain state ending with the \enquote{string} $\beta\alpha\beta$ we may add to it either an $\alpha$ or a $\beta$. If we further extend this state, haven chosen to add $\alpha$, we are forced, now, to add to the \enquote{string} $\beta\alpha\beta\alpha$ another $\beta$, in which case we return to the previous situation. On the other hand, in the case we have chosen to add a $\beta$, now we are forced to add an $\alpha$ to $\beta\alpha\beta\beta$ and then further add an $\beta$ which brings us back to the original situation. As such, the exponential number of states originates in our freedom to duplicate or not any occurrence of a $\beta$ in the chain state.

\end{document}